\documentclass[11pt]{article}
\usepackage[subpreambles=false]{standalone}%
\usepackage[british]{babel}
\usepackage[top=1.5cm, bottom=1.5cm, left=1.5cm, right=1.5cm, headheight=.5cm, headsep=.5cm]{geometry}
\usepackage{caption, subcaption, float}
\usepackage{xcolor}
\usepackage{graphicx, graphics}
\usepackage[unicode, colorlinks = true]{hyperref}
\hypersetup{
colorlinks=true,
linkcolor=[rgb]{.75,.15,.10},
citecolor=[rgb]{.35,.65,.55},
urlcolor=[rgb]{.88,.33,.88}}
\usepackage{minted}

\usepackage[shortlabels]{enumitem}
\usepackage[parfill]{parskip}
\usepackage{amsmath,amsthm,amssymb,amsfonts}
\usepackage{dsfont}
\usepackage{pgfplots}
\usepackage[normalem]{ulem}
\pgfplotsset{compat=1.15}
\usepackage{mathrsfs}
\usetikzlibrary{arrows}
\usepackage{quiver}
\usepackage{authblk}

\def\R{{\mathds R}}

\def\d{{\mathrm d}}

\newcommand\restr[2]{
\left.#1 \vphantom{\Bigr|}\right\lvert_{#2}}
\def\midd{\,\middle\vert\,}

\def\abs#1{\left\lvert#1\right\rvert}

\def\1{\mathds 1}
\def\0{\varnothing}

\def\wt{\widetilde}

\def\sign{\operatorname{sign}}
\DeclareMathOperator{\sech}{sech}

\def\vec#1{\mathbf{#1}}

\newtheorem*{lemma*}{Lemma}

\usepackage{soul}
\definecolor{OliveGreen}{rgb}{.3,.6,.2}
\definecolor{MidnightBlue}{rgb}{.25,.3,.65}
\definecolor{leccol}{rgb}{.9,.5,.14}
\definecolor{myred}{rgb}{.7,.1,.2}

\def\comment#1{}

\def\comment#1{\textcolor{MidnightBlue}{#1}}

\begin{document}
\sloppy
\def\binoppenalty{10000}

\title{Reconstruction of non-linear long tsunami waves from offshore measurements}
\author[1]{Oleksandr Bobrovnikov\footnote{Corresponding author (obobrovnikov@alaska.edu)}}
\author[2]{Alexander Iordan}
\author[3]{Elizabeth Cable}
\author{Jason Peng}
\author[1]{Alexei Rybkin}
\author[4,5]{Efim Pelinovsky}

\affil[1]{University of Alaska Fairbanks, Fairbanks, Alaska, United States}
\affil[2]{Western Colorado University}
\affil[3]{Massachusetts Institute of Technology}
\affil[4]{HSE University, Nizhny Novgorod, Russia}
\affil[5]{Institute of Applied Physics, Nizhny Novgorod, Russia}
\maketitle

\begin{abstract}
We reconstruct the initial elevation and velocity of a long wave from the time series of both quantities
at a (virtual) buoy located at a point \(x = L\) offshore. We tackle this problem within non-linear shallow water equations (SWE) framework.
For a uniformly sloping plane beach and a bay of parabolic cross section, the Carrier--Greenspan transformation exactly linearises SWE, however it maps the buoy from a fixed straight line \(x = L \) to a curve determined by the measurements. This issue is addressed by using the method of data projection. We then investigate the accuracy of the projection and illustrate the reconstruction of the initial conditions with manufactured solutions to the problem.
\end{abstract}

\section{Introduction}
\begin{figure}
    \begin{subfigure}{.44\textwidth}
        \includegraphics[width = \linewidth]{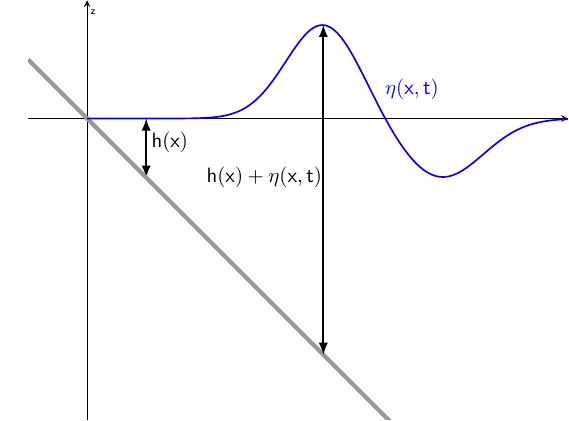}
      \caption{$(x, z)$ cross-sectional view, any \(m\);}\label{fig:cross}
    \end{subfigure}\hfill
    \begin{subfigure}{.46\textwidth}
     \begin{center}
      \includegraphics[width = \linewidth]{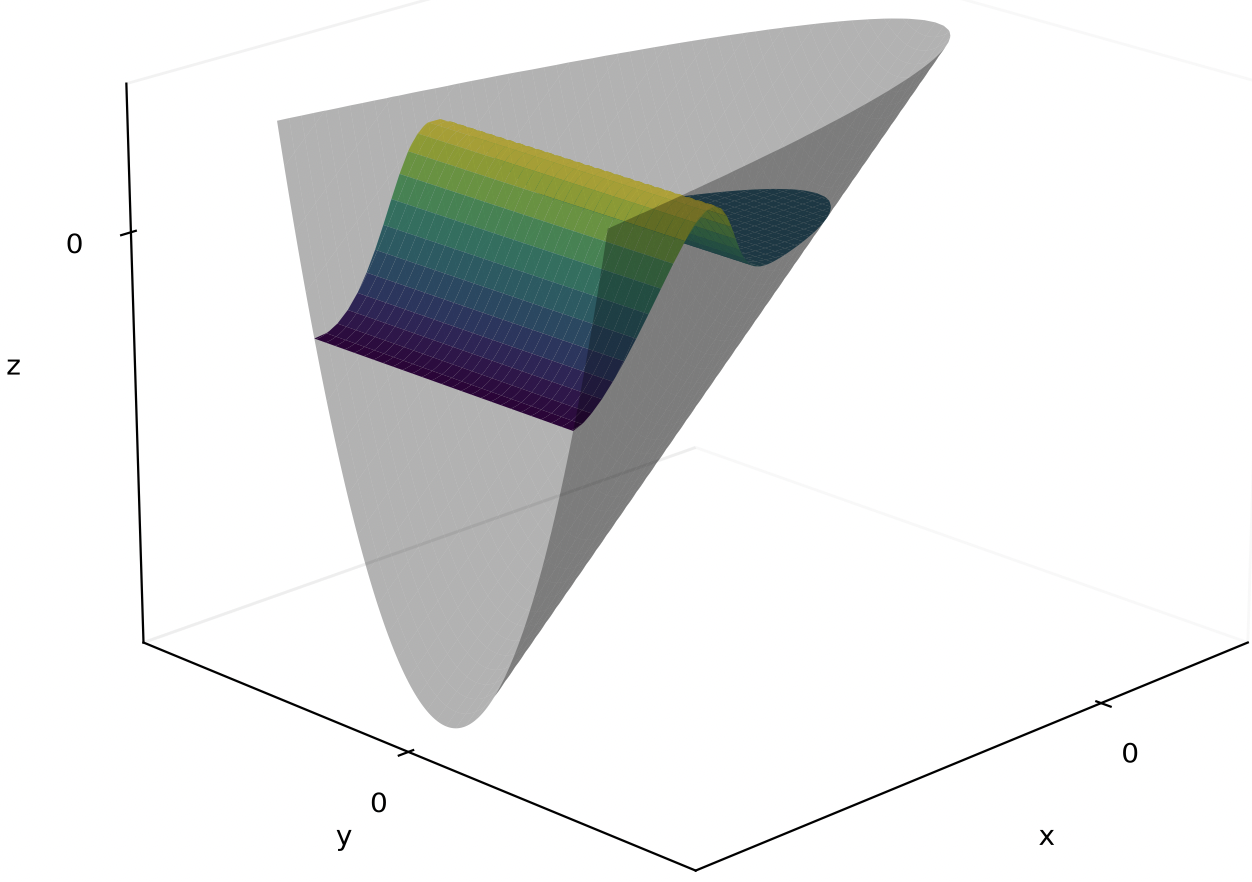}
     \end{center}
      \caption{3D view, \(m=2\);}\label{3dview}
    \end{subfigure}
    \caption{A sketch of the bay geometry. The bathymetry \(b (x, y) = - x + \abs{y}^m \) is in grey, the unperturbed water level is at \(z=0\), and the water level is in blue. The origin corresponds to the unperturbed shoreline.
    }
    \label{fig:bath}
\end{figure}

Tsunamis have a long and rich history of social impact on coastal communities and populations. Their propagation is often studied within one-dimensional shallow water equations (SWE). SWE are a non-linear hyperbolic system, which are well understood numerically, and there is no lack of literature on the topic, see for instance \cite{LeVeque_2002} and references therein.
Nevertheless, explicit analytic solutions, even in cases of idealised bathymetry, can be used as effective benchmarks for numerical schemes and implementations.
It is rare that non-linear equations have explicit solutions, however if we restrict out attention to a specific class of bathymetries, we can obtain a number of beautiful analytical results. Turns out, that for uniformly inclined beach, like in Figure \ref{fig:cross}, or an inclined bay with parabolic cross-section, like in Figure \ref{3dview}, non-linear shallow water equations can be reduced to a linear wave equation. This was shown in \cite{Carrier58} for plane beach and later generalised to parabolic bays in \cite{Rybkin14}.

For bays of our interest with the bottom given as \(b(x, y) = \abs{y}^m - x\), the SWE in dimensionless units read as
\begin{equation}\label{eq:NSWE1}
    \begin{aligned}
      &\partial_t\eta+u \partial_x (x+\eta) +\frac{m}{m+1}(x+\eta)\partial_x u=0,\\
      &\partial_t u+u\partial_x u+\partial_x \eta= 0,\\
    \end{aligned}
\end{equation}
where \(u(x, t)\) is the cross-sectionally averaged velocity, \(\eta(x, t)\) is the surface elevation relative to still water. Note that in the limiting case \(m = \infty\), the bathymetry has rectangular cross-section, or equivalently can be viewed as a uniformly inclined beach.
In this case \eqref{eq:NSWE1} takes, perhaps, a more familiar form
\begin{equation}
\begin{aligned}
     &\partial_t \eta + \partial_x (H u) = 0,\\
     &\partial_t u+u\partial_x u+\partial_x \eta= 0,\\
\end{aligned}
\end{equation}
where \(H = x+ \eta\) is the total depth. 
The dimensional units (with tildes) can be retrieved via
\begin{equation}\label{eq:dim}
\wt{x}= \frac{H_0 }{\alpha}{x},\quad \wt{t}=\sqrt{ \frac{H_0 }{g}}\,\frac{t}{\alpha},\quad \wt{\eta}=H_0{\eta},\quad \wt{u}=\sqrt{H_0 g}\,{u},
\end{equation}
where $H_0 $ is a characteristic wave height, \(\alpha\)  is the bed slope, and $g$ is gravitational acceleration.

The classical problem of tsunami modelling seeks to find the run-up of a wave, that is the vertical displacement of the shoreline, from given initial conditions, velocity \({u(x, 0) = u_0(x)}\) and elevation \({\eta(x, 0) = \eta_0(x)}\). We call this direct, or forward in time problem. The direct problem has been studied in great depth \cite{Carrier58, Synolakis87,Pelin-Maz,Anderson17,Rybkin21}.
More recent focus on the direct problem has been regarding different beach profiles;
many coastal cities in narrow bays are at elevated risk as these profiles amplify 
run-up \cite{Didenkulova13}. Much research has been done in the case of U-shaped 
and power-law bays (see, e.g., \cite{Pudjaprasetya21, Shimozono16, Didenkulova10, Anderson17}). 
Additional complications studied include differing wave shapes \cite{Madsen10} or the 
wave train \cite{Wu21, Mei23}. While our approach in the paper investigates the parabolic and planar bathymetries, arbitrary bay profiles are studied as well, as in \cite{Teng06, Winckler15, sharan2026dry},
as well as branching and bending channels \cite{Shi05, Shi98}. 

One fundamental issue with the direct problem is the need for accurate seismological data 
to determine the initial profile and velocity of the wave. In this light, much attention 
has also been drawn to inverse problems to recover such data \cite{bartlett2026integration}. Finding tsunami initial 
conditions from observations is perhaps even more classical than the direct problem, 
with papers studying this phenomenon as early as 1934, see \cite{Miyabe34}. Research areas
outside of mathematics have naturally encountered this problem as well, as presented in \cite{Fujii05}. Recently, 
our group has begun studying the inverse problem for various situations. This began with \cite{Rybkin23}, which recovered initial conditions from run-up data on an infinite 
plane beach; in \cite{Rybkin24} we expanded this to a general power-shaped channel; in \cite{Rybkin25} 
the inverse problem was further generalised to include non-zero initial velocities; and most recently, 
in \cite{Bobrovnikov26}, we considered a similar problem involving reconstructing data at a buoy from 
shoreline data. Recently, the similar problem of recovery of initial profile was solved using the inverse Riemann transform \cite{Angeli2026}.

Unfortunately, the run-up data is not always available, and alternative approaches to recovering the initial conditions are needed. In this work we focus on recovery of initial conditions of the wave from measurements of water elevation and averaged velocity at a point away from shore, a (virtual) buoy, in contrast to using the the shoreline data. That is, we supplement SWE system \eqref{eq:NSWE1} with boundary conditions \({u(L,t) = u_b(t)}\) and \({\eta(L,t) = \eta_b(t)}\), which correspond to readings at the buoy and seek to recover the initial conditions \({u(x, 0) = u_0(x)}\) and \({\eta(x, 0) = \eta_0 (x)}\).

In Section \ref{sec:nswe} we demonstrate how the boundary value problem (BVP) for SWE can be reduced to a BVP for a linear wave equation by applying Carrier--Greenspan hodograph transformation together with data projection. In Section \ref{sec:hyp_systems} we show how to solve the inverse problem of interest in the hodograph space using the Fourier transform and show how to obtain the solution in the physical space.
Then in Section \ref{sec:phys_probs} we investigate our mathematical solution to the BVP from the physical point of view and show its relevance. 
In Section \ref{sec:numerics} we carry out numerical experiments

\section{The offshore observation problem}\label{sec:nswe}
We consider the following boundary value problem (BVP) for non-linear shallow water equations (NSWE) for inclined power-shaped bathymetries, like in Figure \ref{fig:bath}, given in dimensionless units as
\begin{equation}\label{eq:NSWE}
    \begin{aligned}
      &\partial_t\eta+u \partial_x (x+\eta) +\frac{m}{m+1}(x+\eta)\partial_x u=0,\\
      &\partial_t u+u\partial_x u+\partial_x \eta= 0,\\
      &\eta(L,t) = \eta_b(t), \\ 
      &u(L,t) = u_b(t).
    \end{aligned}
\end{equation}

We call point \(x= L\) a virtual buoy and \(\eta_b(t), u_b(t)\) are readings of water elevation and velocity respectively at the buoy. In a special case \(u_b(t) = 0\), we call this point a wall, since at a physical wall we have boundary condition \(u(L,t) = 0\). One needs to be careful here, as the condition \(u(L,t)=0\) must be \emph{boundary} condition, that is, point \(x=L\) must be boundary point of the domain. 
If, for example, boundary conditions are \(u_b(t) = 0, \eta_b(t)\neq 0\), which physically correspond to a wall being placed at \(x = L\), then by mathematical argument \(u\) and $\eta$ will not be zero for \(x\in(0,L)\), while that would be the case for an actual wall. 
Therefore, one can consider physical domain \(x\in (L,\infty)\), or consider a free boundary problem on \(x < L\). In this work we focus on the interval \(x\in (L, \infty)\). 
We seek to recover the wave from readings $\eta_b(t), u_b(t)$ at $x = L$ by solving the BVP \eqref{eq:NSWE}.

\subsection{Carrier--Greenspan transformation}
We mentioned earlier that the BVP \eqref{eq:NSWE} is a free boundary problem, meaning the domain depends on the solution itself. Indeed, during the run-up of the wave, the domain changes from \((0,\infty)\)  to \((-R(t),\infty)\), where \(R(t)\) is vertical displacement of the shoreline (run-up).
A modification of the classical Carrier-Greenspan (CG) hodograph transformation \cite{Carrier58} can be used to exactly linearise NSWE and fix free boundary.
It introduces new independent variables \(\sigma, \tau\) and new functions \(\phi,\psi\) as
\begin{equation}\label{eq:CG}
    \sigma = x + \eta(x,t),\quad
    \tau = t-u(x,t),\quad
    \phi(\sigma,\tau) = u(x,t),\quad 
    \psi(\sigma,\tau) = \eta(x,t) + u^2(x,t)/2.    
\end{equation}  
Under the Carrier-Greenspan transformation, the BVP \eqref{eq:NSWE} becomes
\begin{equation}\label{eq:hyp_sys}
\begin{aligned}
     & \partial_\tau \psi + \frac{m }{m+1} \sigma \partial_\sigma \phi + \phi = 0, \\
     & \partial_\tau \phi + \partial_\sigma \psi = 0,\\ 
     & \psi(\sigma_b(\tau), \tau) = \eta_b(\gamma_b(\tau)) + u^2_b(\gamma_b(\tau)) / 2, \\ 
     & \phi(\sigma_b(\tau), \tau) = u_b(\gamma_b(\tau)).
\end{aligned}
\end{equation}
We draw the reader's attention to the fact that the boundary conditions are specified on a parametric curve \(\Gamma_b = \left\{ (\sigma_b(\tau), \tau) \midd \gamma_b(\tau) \geq 0 \right\}\) in the hodograph plane, which itself depends on the boundary conditions in the physical space. Here \(\gamma_b(\tau)\) is the inverse function of \(\tau = t - u_b(t)\), and \(\sigma_b(\tau) = L + \eta_b(\gamma_b(\tau))\). The method of data projections \cite{Rybkin21} can be used to replace the BVP \eqref{eq:hyp_sys} with a new BVP with boundary data once again specified on the straight line \(\sigma=L\) (with as small an error as one desires). The method utilises Taylor formula and hyperbolic nature of system \eqref{eq:hyp_sys}. After the method of data projections is performed, one obtains the BVP
\begin{equation}\label{eq:transformed_bc}
\begin{aligned}
     & \partial_\tau \psi + \frac{m }{m+1} \sigma \partial_\sigma \phi + \phi = 0, \\
     & \partial_\tau \phi + \partial_\sigma \psi = 0,\\ 
      &   \psi(L,\tau) = f(\tau),\quad \\ & \phi(L,\tau) = -g(\tau),
\end{aligned}
\end{equation}
which is a linear hyperbolic system. (The negative sign in the final equation appears for convenience.) Functions \(f,g\) can be found from the boundary conditions using the method of data projections as
\begin{equation}\label{eq:proj}
     \begin{pmatrix}
        -g(\tau) \\ f(\tau)
     \end{pmatrix}
     =
     \sum_{k=0}^n \frac{(L-\sigma_b(\tau))^k}{k!} \partial_\sigma^k \restr{\vec{\Phi}}{\Gamma_b}.
\end{equation}
Here \(n\) is the order of projection, \(\Phi = (\phi, \psi)^\top\) 
\begin{equation}\label{eq:proj_Phi}
     \restr{\partial^k_\sigma \vec{\Phi}}{\Gamma_b} = 
     D^{-1}\left( \partial_\tau + B_{k-1}\right) D^{-1}\left( \partial_\tau + B_{k-2}\right)\dots
     D^{-1}\left( \partial_\tau + B_{0}\right) \begin{pmatrix}
        u_b(\gamma_b(\tau)) \\ 
        \eta_b(\gamma_b(\tau)) + u_b^2(\gamma_b(\tau)) / 2
     \end{pmatrix},
\end{equation}
where
\begin{equation}\label{eq:projBD}
    D = \begin{pmatrix}
            \sigma_b'(\tau) & -1 \\
            -\frac{m}{m+1}\sigma_b(\tau) & \sigma_b'(\tau)
        \end{pmatrix},\quad
    B_k = \begin{pmatrix}
        0 & 0 \\
        1 + k \frac{m}{m+1} & 0
        \end{pmatrix}.
\end{equation}
It is worth noting that the Carrier-Greenspan transform works only for non-breaking waves. We release this restriction and assume that the wave does not break on some interval \((\epsilon,+\infty)\).
\section{Reconstruction in the hodograph plane}\label{sec:hyp_systems}
In this section we focus on solving the BVP \eqref{eq:transformed_bc} in two special cases: \(m = 2\) (parabolic bay) and \(m = \infty\) (plane beach).
The hyperbolic system from \eqref{eq:transformed_bc} can be then written as a second order equation
         \begin{equation} \label{eq:wave}
    \partial^2_\tau\psi = \frac{m}{m+1}\sigma\partial^2_\sigma\psi + \partial_\sigma\psi
\end{equation}
together with boundary conditions
\begin{equation}\label{eq:bc_for_wave}
         \psi(L,\tau) = f(\tau),\quad \partial_\sigma \psi(L,\tau) = g'(\tau).
\end{equation}
Let now \(\rho = \sqrt{\sigma}\). Then (\ref{eq:wave}, \ref{eq:bc_for_wave}) becomes (technically, this is not the same \(\psi\), but we will let it slide)
\begin{equation}\label{eq:wave_general_m}
\begin{aligned}
    &\partial^2_\tau\psi = a \partial^2_\rho\psi + \frac{1}{\rho} \partial_\rho \psi \left(\frac{1}{2}-a\right),
    \\ 
    &\psi(\sqrt{L},\tau) = f(\tau),%
    \\ 
    &\partial_\rho\psi(\sqrt{L}, \tau) = 2\sqrt{L} g'(\tau),
\end{aligned}
\end{equation}
where \(a = m / 4(m+1)\). This is a wave equation (or Euler-Poisson-Darboux equation), which for particular values of \(m\) can be reduced to a particularly nice form. In the case \(m = 2\) it can be reduced to the classical wave equation, and in the case \(m = \infty\) it can be reduced to the radial part of the wave equation in polar coordinates.

In what follows we use the following convention for the Fourier transform:
\begin{equation}\label{eq:fourier}
    \hat{f}(\omega) = \int_{\mathbb{R}}f(\tau)e^{-i\omega \tau}\,\d \tau, 
    \quad
    f(\tau) = \frac{1}{2\pi}\int_{\mathbb{R}}\hat{f}(\omega)e^{i\omega \tau}\,\d\omega.
\end{equation}

\subsection{Parabolic bay}
For parabolic bay \(m = 2\), so \(a = 1 / 6\), so the BVP  \eqref{eq:wave_general_m} reads as
\begin{equation}\label{eq:transformed_bc_m2}
\begin{aligned}
      &\partial^2_\tau\psi = \frac{1}{6} \partial^2_\rho\psi + \frac{1}{3 \rho} \partial_\rho \psi ,
         \\ 
         &\psi(\sqrt{L},\tau) = f(\tau),
         \\ 
         &\partial_\rho\psi(\sqrt{L}, \tau) = 2\sqrt{L} g'(\tau).
\end{aligned}
\end{equation}
Under the Fourier transform, the BVP \eqref{eq:transformed_bc_m2} becomes
\begin{equation}\label{eq:transformed_bc_m2_fourier}
\begin{aligned}
    &\frac{1}{6} \partial^2_\rho\hat\psi + \frac{1}{3 \rho} \partial_\rho \hat\psi + \omega^2 \hat\psi =0,
    \\ 
    &\hat\psi(\sqrt{L},\omega) = \hat f(\omega),
    \\ 
    &\partial_\rho\hat \psi(\sqrt{L}, \omega ) = 2i \omega\sqrt{L} \hat g(\omega).
\end{aligned}
\end{equation}
Solving the family of ordinary differential equations yields
\begin{equation}\label{eq:ode_m2}
\begin{aligned}
    &\hat\psi(\rho, \omega) = A(\omega) \frac{\sin (\sqrt 6 \omega \rho)}{\rho}+B(\omega)\frac{\cos(\sqrt{6} \omega \rho)}{\rho}, \\ 
    &\partial_\rho\hat \psi(\rho, \omega) = A(\omega )\left(-\frac{ \sin \left(\sqrt{6} \rho  \omega \right)}{\rho ^2}+\frac{\sqrt{6} \omega \cos \left(\sqrt{6} \rho  \omega \right)}{\rho }\right) +B(\omega) \left(-\frac{ \cos \left(\sqrt{6} \rho \omega \right)}{\rho ^2}-\frac{\sqrt{6} \omega \sin \left(\sqrt{6} \rho \omega \right)}{\rho }\right).
\end{aligned}
\end{equation}
One can now plug in \(\rho = \sqrt{L}\) and obtain a linear system on \(A(\omega), B(\omega)\). Its solution is
\begin{equation}
    \begin{aligned}
        &A(\omega) = \frac{(\hat f(\omega)+2i \omega {L} \hat g(\omega) ) \cos \left(\sqrt{6 L}  \omega \right)}{\sqrt{6} \omega }+\hat f(\omega) \sqrt{L}  \sin \left(\sqrt{6L}   \omega \right), \\ 
        & B(\omega) = \hat f(\omega) \sqrt{L}  \cos \left(\sqrt{6L}  \omega \right)-\frac{(\hat f(\omega)+2i \omega {L} \hat g(\omega)  ) \sin \left(\sqrt{6L}  \omega \right)}{\sqrt{6} \omega }.
    \end{aligned}
\end{equation}
Now we need to take inverse Fourier transform in order to find \(\psi(\rho, \tau)\). First, we rewrite \eqref{eq:ode_m2} in a nicer form
\begin{equation}
\begin{aligned}
    \hat\psi(\rho, \omega) = \hat f(\omega) \hat F(\rho, \omega) + \hat g(\omega) \hat G(\rho, \omega),
\end{aligned}
\end{equation}
by grouping corresponding terms and using trigonometric identities. Here
\begin{equation}
\begin{aligned}
    &\hat F(\rho, \omega) = \frac{\sin \left(\sqrt{6}\omega(\rho-\sqrt{L})\right)}{\sqrt{6}\omega\rho}+\frac{\sqrt{L}\cos \left(\sqrt{6}\omega(\rho-\sqrt{L})\right)}{\rho}, \\ 
    &\hat G(\rho, \omega) = \frac{2 i L }{\sqrt{6} \rho} \sin \left(\sqrt{6} \omega  \left(\rho - \sqrt{L}\right)\right).
\end{aligned}
\end{equation}
After that we can explicitly write
\begin{equation}
     \psi(\rho,\tau) = f(\tau) * F(\rho, \tau) + g(\tau) * G(\rho, \tau),
\end{equation}
where \(*\) denotes convolution.
We then find inverse Fourier transforms of \(\hat{F}, \hat{G}\) as
\begin{equation}
\begin{aligned}
    F(\rho, \tau) &= \frac{\sqrt{L}}{2\rho} \left(\delta \left(\tau +\sqrt{6}\rho-\sqrt{6L}\right)+\delta \left(\tau -\sqrt{6} \rho +\sqrt{6L}\right)\right)
    \\&\phantom{=}
    +\frac{1}{4 \sqrt{6} \rho }\left(\sign\left(\tau +\sqrt{6}\rho-\sqrt{6L}\right) -\sign\left(\tau -\sqrt{6} \rho +\sqrt{6L}\right)\right),
    \\
    G(\rho, \tau) &= \frac{L}{\sqrt{6} \rho} \left(\delta \left(\tau + \sqrt{6}\rho-\sqrt{6L}\right)-\delta \left(\tau -\sqrt{6} \rho +\sqrt{6L}\right)\right).
\end{aligned}
\end{equation}
Then we compute the convolutions \(f*F\) and \(g*G\): 
\begin{equation}
\begin{aligned}
    f(\tau)*F(\rho, \tau) &= \frac{\sqrt{L}}{2 \rho } \left(f\left(\tau+\sqrt{6} \rho -\sqrt{6L}\right)+f\left(\tau -\sqrt{6} \rho + \sqrt{6L}\right)\right)+ \frac{1}{2\sqrt{6} \rho}\int_{\tau - \sqrt{6}\rho + \sqrt{6L}}^{\tau + \sqrt{6}\rho - \sqrt{6L}} f(\chi)\,\d \chi,
    \\
    g(\tau) * G(\rho, \tau) &= \frac{L}{\sqrt{6} \rho} \left(g\left(\tau+\sqrt{6} \rho -\sqrt{6L}\right)-g\left(\tau -\sqrt{6} \rho + \sqrt{6L}\right)\right).
\end{aligned}
\end{equation}

Finally, we write the complete expression for \(\psi(\sigma, \tau)\):
\begin{equation}\label{eq:psi_simpl_sol_m2}
\begin{aligned}
    \psi(\sigma, \tau) &= 
    \frac{\sqrt{L}}{2 \sqrt{\sigma} } \left(f\left(\tau+\sqrt{6\sigma} -\sqrt{6L}\right)+f\left(\tau -\sqrt{6\sigma} + \sqrt{6L}\right)\right)+ \frac{1}{2\sqrt{6\sigma}}\int_{\tau - \sqrt{6\sigma} + \sqrt{6L}}^{\tau + \sqrt{6\sigma} - \sqrt{6L}} f(\chi)\,\d \chi
    \\
    &\phantom{=}
    +\frac{L}{\sqrt{6\sigma}} \left(g\left(\tau+\sqrt{6\sigma} -\sqrt{6L}\right)-g\left(\tau -\sqrt{6\sigma} + \sqrt{6L}\right)\right).
\end{aligned}
\end{equation}

\subsection{Plane beach}
For the plane beach \(m = \infty\), so \(a = 1 / 4\), so the BVP  \eqref{eq:transformed_bc} reads as
\begin{equation}
\begin{aligned}
        &\partial^2_\tau\psi = \frac{1}{4} \partial^2_\rho\psi + \frac{1}{4\rho} \partial_\rho \psi,
        \\ 
        &\psi(\sqrt{L},\tau) = f(\tau),
        \\ 
        &\partial_\rho\psi(\sqrt{L}, \tau) = 2\sqrt{L} g'(\tau).
\end{aligned}
\end{equation}
Analogously to our \eqref{eq:ode_m2} above, through the Fourier transform we obtain
\begin{equation}\label{eq:plane_psi}
    \begin{aligned}
        \hat \psi (\rho, \omega) &=A(\omega ) J_0(2 \rho  \omega )+B(\omega ) Y_0(2 \rho \omega), 
        \\ 
        \partial_\rho \hat \psi (\rho,\omega) &= -2 \omega A(\omega ) J_1(2 \rho \omega )-2 \omega  B(\omega ) Y_1(2 \rho \omega ).
    \end{aligned}
\end{equation}
We pause here for a moment to draw the readers attention to the expression for \(\hat \psi\). Typically, the Bessel function of the second kind \(Y_0 \) is discarded in order to have a solution bounded at zero. This assumption imposes compatibility conditions on the boundary data \(\eta_b(t), u_b(t)\) (see e.g. \cite{Antuono07}).   
We plug \(\rho = \sqrt{L}\) into \eqref{eq:plane_psi} and solve to obtain 
\begin{equation}
    \begin{aligned}
        A(\omega) &= -\pi\omega\sqrt{L}\left(\hat{f}(\omega)Y_1(2\omega\sqrt{L}) +i \sqrt{L} \hat{g}(\omega)Y_0(2\omega\sqrt{L})\right),
        \\
        B(\omega) &= \pi\omega\sqrt{L}\left(\hat{f}(\omega)J_1(2\omega\sqrt{L})+i \sqrt{L}\hat{g}(\omega)J_0(2\omega\sqrt{L})\right),
    \end{aligned}
\end{equation}
and therefore
\begin{equation}\label{eq:plane_psi_hat}
    \begin{aligned}
        \hat{\psi}(\rho,\omega) = \pi\omega\sqrt{L} &\biggl[\hat{f}(\omega) \left(J_1(2\omega\sqrt{L}) Y_0(2\omega\rho) - Y_1(2\omega\sqrt{L}) J_0(2\omega\rho)\right) \\ 
        &+ i \sqrt{L} \hat{g}(\omega) \left(J_0(2\omega\sqrt{L}) Y_0(2\omega\rho) - Y_0(2\omega\sqrt{L}) J_0(2\omega\rho)\right)\biggr].
    \end{aligned}
\end{equation}

We can follow a similar convolution strategy as the previous subsection to take the inverse Fourier transform. We rewrite \eqref{eq:plane_psi_hat} as
\begin{equation}
     \hat\psi(\rho, \omega) = \sqrt{L}\hat f(\omega) \hat F(\rho, \omega) + i\omega L\hat g(\omega) \hat G(\rho, \omega),
\end{equation}
where this time, 
\begin{equation}
\begin{aligned}\label{eq:F_G_hats}
    &\hat F(\rho, \omega) = \pi\omega \left(J_1(2\omega\sqrt{L}) Y_0(2\omega\rho) - Y_1(2\omega\sqrt{L}) J_0(2\omega\rho)\right),
    \\
    &\hat G(\rho, \omega) = \pi\left(J_0(2\omega\sqrt{L}) Y_0(2\omega\rho) - Y_0(2\omega\sqrt{L}) J_0(2\omega\rho)\right).
\end{aligned}
\end{equation}
Once again by the convolution theorem, we get
\begin{equation}\label{eq:psi_m_inf}
    \psi(\rho,\tau) = \sqrt{L}f(\tau) * F(\rho, \tau) + Lg'(\tau) * G(\rho, \tau)
\end{equation}
Now we must find the inverse transforms of \(\hat{F}, \hat{G}\).
This can be done numerically; there is, however, a closed-form expression which we present in Appendix \ref{app:bessel_int}.

\subsection{General \(m\)}
The approach outlined above can be generalised to arbitrary \(m\), at least numerically. 
One needs to take the Fourier transform of \eqref{eq:wave_general_m} in \(\tau\):
\begin{equation}
    \begin{aligned}
        a \partial^2_\rho \hat\psi + \frac{1}{\rho} \partial_\rho \hat\psi \left(\frac{1}{2}-a\right) + \omega^2 \hat \psi = 0.
    \end{aligned}
\end{equation}
Then
\begin{equation}\label{eq:big_system}
    \begin{aligned}
        \hat \psi(\rho, \omega) &= 
        A(\omega) \rho^{1 - 1 / 4a} J_{1 - 1 / 4a}\left(\frac{\omega \rho}{\sqrt{a}}\right)+B(\omega) \rho^{1 - 1 / 4a} Y_{1 - 1 / 4a}\left(\frac{\omega \rho}{\sqrt{a}}\right),
        \\ 
        \partial_\rho \hat \psi (\rho,\omega) &= 
        \frac{\rho ^{-\frac{1}{4 a}}}{4a} \left( 
        A(\omega ) \left((4 a-1) J_{1-\frac{1}{4 a}}\left(\frac{\rho  \omega }{\sqrt{a}}\right)+2 \sqrt{a} \rho  \omega  \left(J_{-\frac{1}{4 a}}\left(\frac{\rho  \omega }{\sqrt{a}}\right)-J_{2-\frac{1}{4 a}}\left(\frac{\rho  \omega }{\sqrt{a}}\right)\right)\right)
        \right. \\ & \left.
        \phantom{=}+B(\omega ) \left((4 a-1) Y_{1-\frac{1}{4 a}}\left(\frac{\rho  \omega }{\sqrt{a}}\right)+2 \sqrt{a} \rho  \omega  \left(Y_{-\frac{1}{4 a}}\left(\frac{\rho  \omega }{\sqrt{a}}\right)-Y_{2-\frac{1}{4 a}}\left(\frac{\rho  \omega }{\sqrt{a}}\right)\right)\right)\right).
    \end{aligned}
\end{equation}
Then one would need to take the Fourier transform of the boundary conditions so that \eqref{eq:big_system} becomes a linear system on \(A(\omega)\) and \(B(\omega)\). After one finds \(A\) and \(B\), it is left to take the inverse Fourier transform in order to recover \(\psi(\rho,\tau)\).

\section{Solution in physical space}\label{sec:sol_in_phys_space}
Once system \eqref{eq:transformed_bc} is solved for \(\psi(\sigma, \tau)\), we obtain the solution \(\eta(x,t), u(x,t)\) in the physical space by performing inverse Carrier-Greenspan transform \eqref{eq:CG}. Since we want to find the initial conditions in the physical space, we need to find \(u = \phi\) and \(\eta = \psi - \phi^2 / 2\) on the curve \(\tau + \phi(\sigma, \tau) = 0\).  This can be easily done numerically, once values of \(\sigma,\tau,\psi,\) and \(\phi\) are given as vectors and matrices.

\section{Physical problems}\label{sec:phys_probs}

In this section we investigate some physical problems to both see if our solution is physically relevant, and further investigate system \eqref{eq:transformed_bc}. It is worth noting that in this section we consider zeroth order projections (linearised version) since in this case expressions become explicit. Non-linear approach of recovery of the initial conditions from the reading at the observation station is, however, quite trivial: given water elevation at the wall \(\eta(L, t)\) and velocity \(u(L,t)\), one would need to do the Carrier-Greenspan transform \eqref{eq:CG} and utilise formula \eqref{eq:proj} to obtain the boundary value problem for hyperbolic system \eqref{eq:transformed_bc} in the hodograph plane. 
\subsection{Moving the observation point towards the shore}
We move the buoy (or, in the special case of zero velocity, the wall) to the shore, that is, we take the limit as \(L \to 0\).

First we consider the case with the wall.
If we take \(g = 0\), then  \eqref{eq:psi_simpl_sol_m2} reads as
\begin{equation}\label{eq:psi_simpl_sol_m2_gzero}
\begin{aligned}
    \psi(\rho, \tau)&=
    \restr{\left( \frac{\sqrt{L}}{2\rho} f +
     \frac{\partial^{-1}}{2\sqrt{6}\rho }f\right)}{\tau+\sqrt{6} \rho -\sqrt{6L}}
    +\restr{\left( \frac{\sqrt{L}}{2\rho} f 
    -\frac{\partial^{-1}}{2\sqrt{6}\rho }f
    \right)}{\tau -\sqrt{6} \rho + \sqrt{6L}}.
\end{aligned}
\end{equation}
Now imagine that we are moving the wall towards the shore (take the limit as \(L \to 0\)). Then \eqref{eq:psi_simpl_sol_m2_gzero} becomes
\begin{equation}\label{eq:psi_simpl_sol_m2_gzero_Lzero}
\begin{aligned}
    \psi(\rho, \tau)&=
    \restr{
     \frac{\partial^{-1}}{2\sqrt{6}\rho }f}{\tau+\sqrt{6} \rho}
    -\restr{\frac{\partial^{-1}}{2\sqrt{6}\rho }f
    }{\tau -\sqrt{6} \rho} = \frac{1}{2\sqrt{6}\rho} \int_{\tau - \sqrt{6}\rho}^{\tau + \sqrt{6}\rho} f(\chi)\,\d \chi.
\end{aligned}
\end{equation}
If we now take \(\rho \to 0\), we get the obvious relation
\begin{equation}
     \psi(0,\tau) = \psi(\sqrt{L},\tau) = f(\tau),
\end{equation}
so this solution holds.

Now let us move the buoy to the shore, that is, \(g\) is not necessarily zero. Recall \eqref{eq:psi_simpl_sol_m2}:
\begin{equation*}
\begin{aligned}
    \psi(\sigma, \tau) &= 
    \frac{\sqrt{L}}{2 \sqrt{\sigma} } \left(f\left(\tau+\sqrt{6\sigma} -\sqrt{6L}\right)+f\left(\tau -\sqrt{6\sigma} + \sqrt{6L}\right)\right)+ \frac{1}{2\sqrt{6\sigma}}\int_{\tau - \sqrt{6\sigma} + \sqrt{6L}}^{\tau + \sqrt{6\sigma} - \sqrt{6L}} f(\chi)\,\d \chi
    \\
    &\phantom{=}
    +\frac{L}{\sqrt{6\sigma}} \left(g\left(\tau+\sqrt{6\sigma} -\sqrt{6L}\right)-g\left(\tau -\sqrt{6\sigma} + \sqrt{6L}\right)\right).
\end{aligned}
\end{equation*}
This solution holds for all \((L, \sigma, \tau)\in (0,\infty)\times(0,\infty)\times \R\). First, suppose \(\sigma = L\) and take \(\sigma, L \to 0\). We obtain
\begin{equation}
\begin{aligned}
    \psi(0, \tau) &= 
    f(\tau) + 0
    +\lim_{\sigma \to 0 }\frac{\sqrt{\sigma}}{\sqrt{6}} \cdot 0 = f(\tau).
\end{aligned}
\end{equation}
Again, nothing suspicious here. 
Now again in \eqref{eq:psi_simpl_sol_m2} we take \(L \to 0\), but this time we only assume \(\sigma > 0\). We get  
\begin{equation}
\begin{aligned}
    \psi(\sigma, \tau) &= 
    0 
    + \frac{1}{2\sqrt{6\sigma}}\int_{\tau - \sqrt{6\sigma}}^{\tau + \sqrt{6\sigma}} f(\chi)\,\d \chi
    +0.
\end{aligned}
\end{equation}
If we now take \(\sigma \to 0\) we will again obtain \(\psi(0,\tau) = f(\tau)\). 

If we however attempt to to first take \(\sigma \to 0\) in \eqref{eq:psi_simpl_sol_m2}, then we face difficulties since the limit does not exist. That is, this solution is singular at zero.

\subsection{Computation of discharge}
Now we want to compute the quantity of discharge, which is the product of cross-section averaged velocity, in our case \(\phi\), and the cross-section area, which for our parabolic bathymetry is given as \(S(\sigma) \sim \sigma^{3/2}\) \cite{Rybkin21}.  Let us return to \eqref{eq:psi_simpl_sol_m2}. Once \(\psi(\sigma, \tau)\) is found, one can find \(\phi(\sigma, \tau)\) from the original hyperbolic system \eqref{eq:hyp_sys} as
\begin{equation}
     \phi(\sigma, \tau) = -\int_{-\infty}^{\tau} \partial_\sigma \psi(\sigma, \xi)\,\d \xi
\end{equation}
(we assume that everything vanishes as \(t \to \infty\)).
Then we consider quantity \(Q \sim \sigma^{3 / 2} \phi\) which is proportional to the discharge; we do not care about the constant of proportionality since we only want to know whether is is zero, infinite, or finite.
We compute
\begin{equation}\label{eq:sigma_phi_ma}
\begin{aligned}
      \sigma^{3 / 2} \phi (\sigma, \tau) &= \frac{1}{24 }  \int_{-\infty }^{\tau } 6 \sqrt{6L} \sqrt{\sigma } \left(f'\left(\sqrt{6L}-\sqrt{6\sigma}+t\right)-f'\left(-\sqrt{6L}+\sqrt{6\sigma}+t\right)\right)
     \\
     &\phantom{=}+
     \sqrt{6} \left(\int_{\sqrt{6L}-\sqrt{6\sigma}+t}^{-\sqrt{6L}+\sqrt{6\sigma}+t} f(\chi ) \, \d \chi \right)+6 \left(\sqrt{L}-\sqrt{\sigma }\right) f\left(-\sqrt{6L}+\sqrt{6\sigma}+t\right)
     \\
     &\phantom{=}+
     6 \left(\sqrt{L}-\sqrt{\sigma }\right) f\left(\sqrt{6L}-\sqrt{6\sigma}+t\right)
     \\
     &\phantom{=}
     -2 L \left(6 \sqrt{\sigma } \left(g'\left(-\sqrt{6L}+\sqrt{6\sigma}+t\right)
     +
     g'\left(\sqrt{6L}-\sqrt{6\sigma}+t\right)\right)   
     \right.
     \\
     &\phantom{=}+
     \left.
     \sqrt{6} \left(-g\left(-\sqrt{6L}+\sqrt{6\sigma}+t\right)\right)
     +\sqrt{6} g\left(\sqrt{6L}-\sqrt{6\sigma}+t\right)\right) \, \d t.
\end{aligned}
\end{equation}

Also we can compute
\begin{equation}\label{eq:sigma_phi_dTau_mat}
\begin{aligned}
     \sigma^{3 / 2} \partial_\tau \phi &= 
  -\frac{1}{2} \sqrt{\frac{3}{2}} \sqrt{L \sigma} f'\left(-\sqrt{6L}+\sqrt{6\sigma}+\tau\right)+\frac{1}{2} \sqrt{\frac{3}{2}} \sqrt{L \sigma} f'\left(\sqrt{6L}-\sqrt{6\sigma}+\tau\right)
  \\
     &\phantom{=}
     +
     \frac{1}{4\sqrt{6}}{\int_{\sqrt{6L}-\sqrt{6\sigma}+\tau}^{-\sqrt{6L}+\sqrt{6\sigma}+\tau} f(\chi ) \, \d \chi }
     -\frac{\sqrt{\sigma}}{4} f\left(-\sqrt{6L}+\sqrt{6\sigma}+\tau\right)+\frac{\sqrt{L} f\left(-\sqrt{6L}+\sqrt{6\sigma}+\tau\right)}{4}
     \\
     &\phantom{=}
     -\frac{\sqrt{\sigma}}{4} f\left(\sqrt{6L}-\sqrt{6\sigma}+\tau\right)+\frac{\sqrt{L} f\left(\sqrt{6L}-\sqrt{6\sigma}+\tau\right)}{4 }-\frac{1}{2} L \sqrt{\sigma} g'\left(-\sqrt{6L}+\sqrt{6\sigma}+\tau\right)
     \\
     &\phantom{=}
     -\frac{1}{2} L \sqrt{\sigma} g'\left(\sqrt{6L}-\sqrt{6\sigma}+\tau\right)+\frac{L g\left(-\sqrt{6L}+\sqrt{6\sigma}+\tau\right)}{2 \sqrt{6}}-\frac{L g\left(\sqrt{6L}-\sqrt{6\sigma}+\tau\right)}{2 \sqrt{6}}
     .
\end{aligned}
\end{equation}

Therefore, even though run-up obtained from this computation will be infinite, the discharge is finite on the entire domain. If one wishes to find the run-up, it is necessary to use initial conditions and techniques of \cite{Rybkin21} in order to find finite run-up. This happens because typically in \eqref{eq:ode_m2} and \eqref{eq:plane_psi} the singular part ($\rho^{-1} \cos (\sqrt{6} \omega \rho)$ and \(Y_0 (2 \rho \omega)\) respectively) is being discarded. This, however, does not allow one to specify both the surface elevation and the velocity since only one unknown \(A(\omega)\) must be found.

\section{Numerical reconstruction from synthetic buoy records}\label{sec:numerics}

For numerical verification we manufacture solutions to BVP \eqref{eq:NSWE}. We consider initial value problem for NSWE and solve it using methods of \cite{Rybkin21}. While solving the IVP, we record \(\eta(x,t)\) and \(u(x,t)\); in particular, we record \(\eta_b(t) = \eta(L,t)\) and \(u_b(t) = u(L,t)\). We then obtain boundary conditions for our hyperbolic system in the hodograph plane \eqref{eq:transformed_bc} using data projections (\ref{eq:proj}, \ref{eq:proj_Phi}, \ref{eq:projBD}). We take only the first order of projections as higher orders are excessively complex for only a small precision gain. We return to this issue later. Then we solve \eqref{eq:transformed_bc} via \eqref{eq:psi_simpl_sol_m2} or \eqref{eq:psi_m_inf}, depending on \(m\), and finally we perform inverse CG \eqref{eq:CG}. We plot snapshots of \(\eta(x, t)\) for various initial conditions.

\begin{figure}
\centering
\begin{subfigure}{0.45\textwidth}
  \centering
  \includegraphics[width=\linewidth]{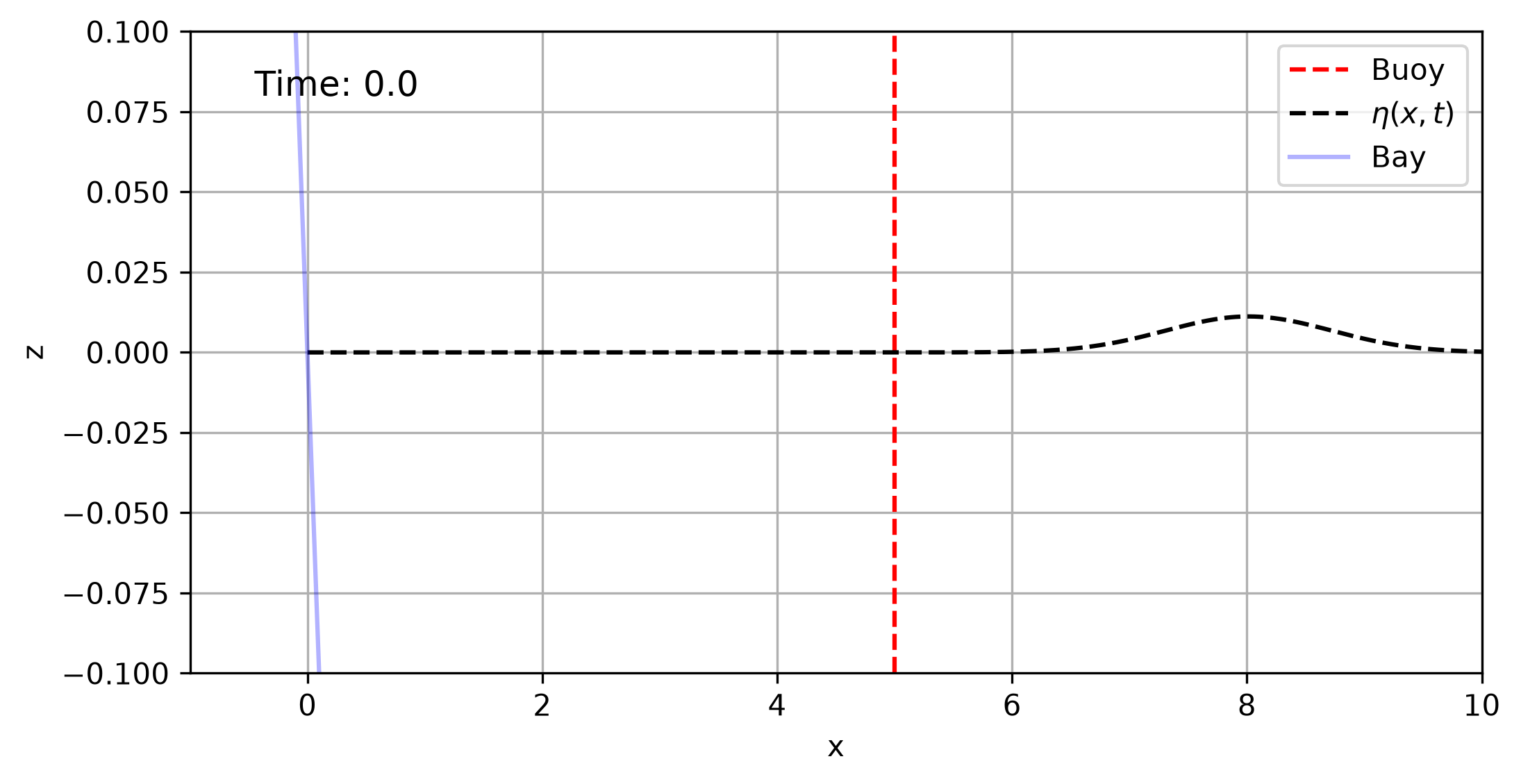}
  \caption{$t = 0.0$}
\end{subfigure}%
\begin{subfigure}{0.45\textwidth}
  \centering
  \includegraphics[width=\linewidth]{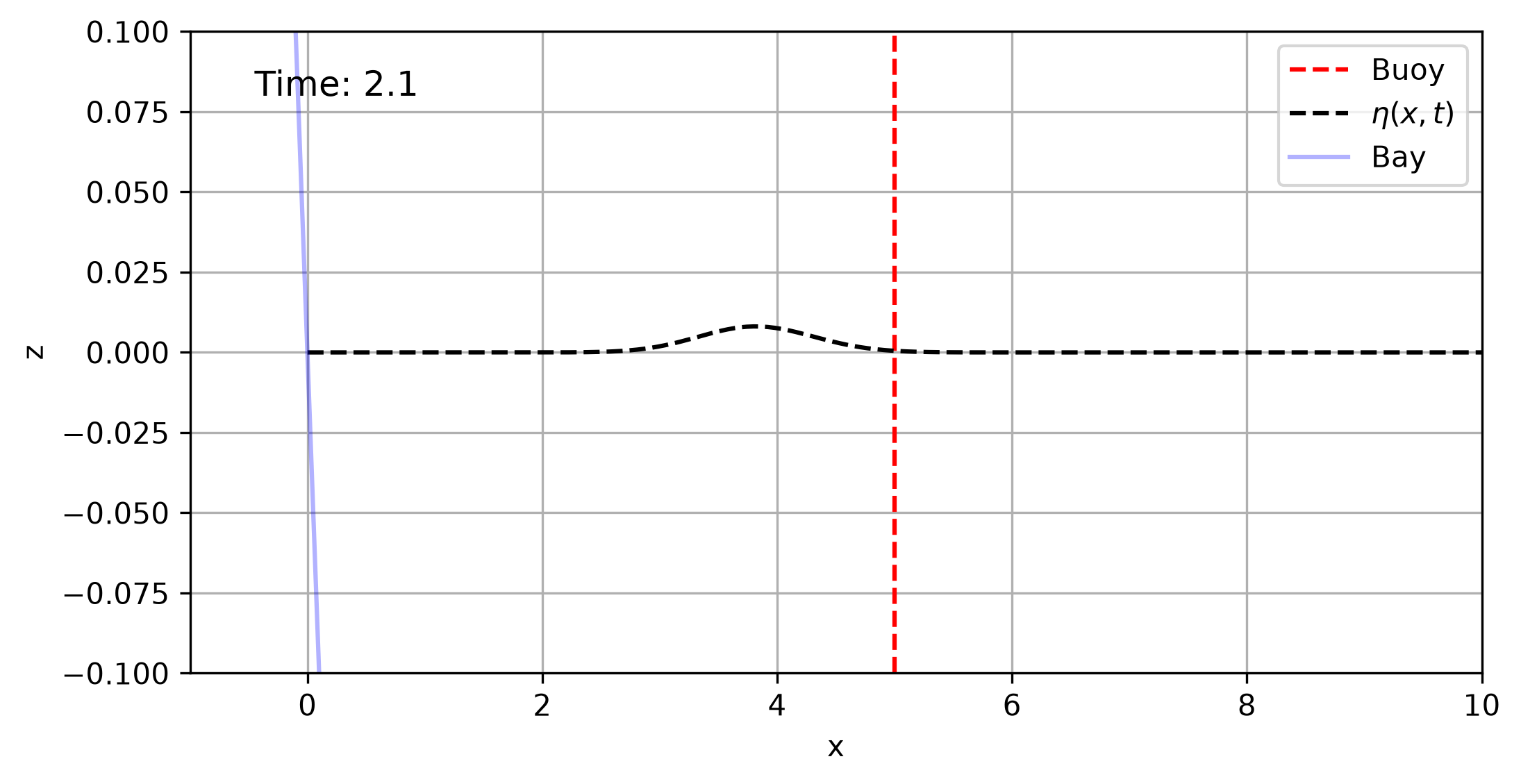}
  \caption{$t = 2.14$}
\end{subfigure}%

\begin{subfigure}{0.45\textwidth}
  \centering
  \includegraphics[width=\linewidth]{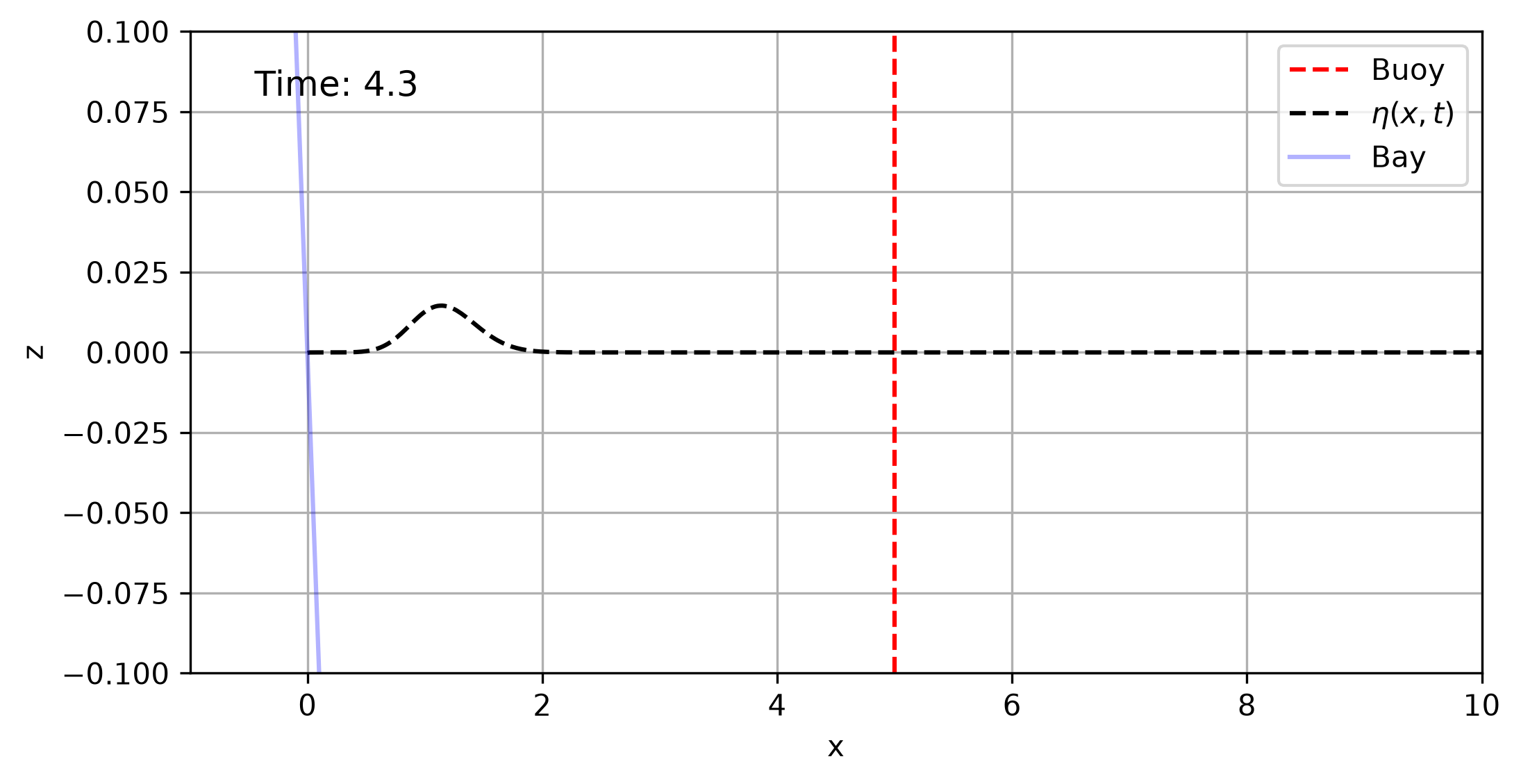}
  \caption{$t = 4.29$}
\end{subfigure}%
\begin{subfigure}{0.45\textwidth}
  \centering
  \includegraphics[width=\linewidth]{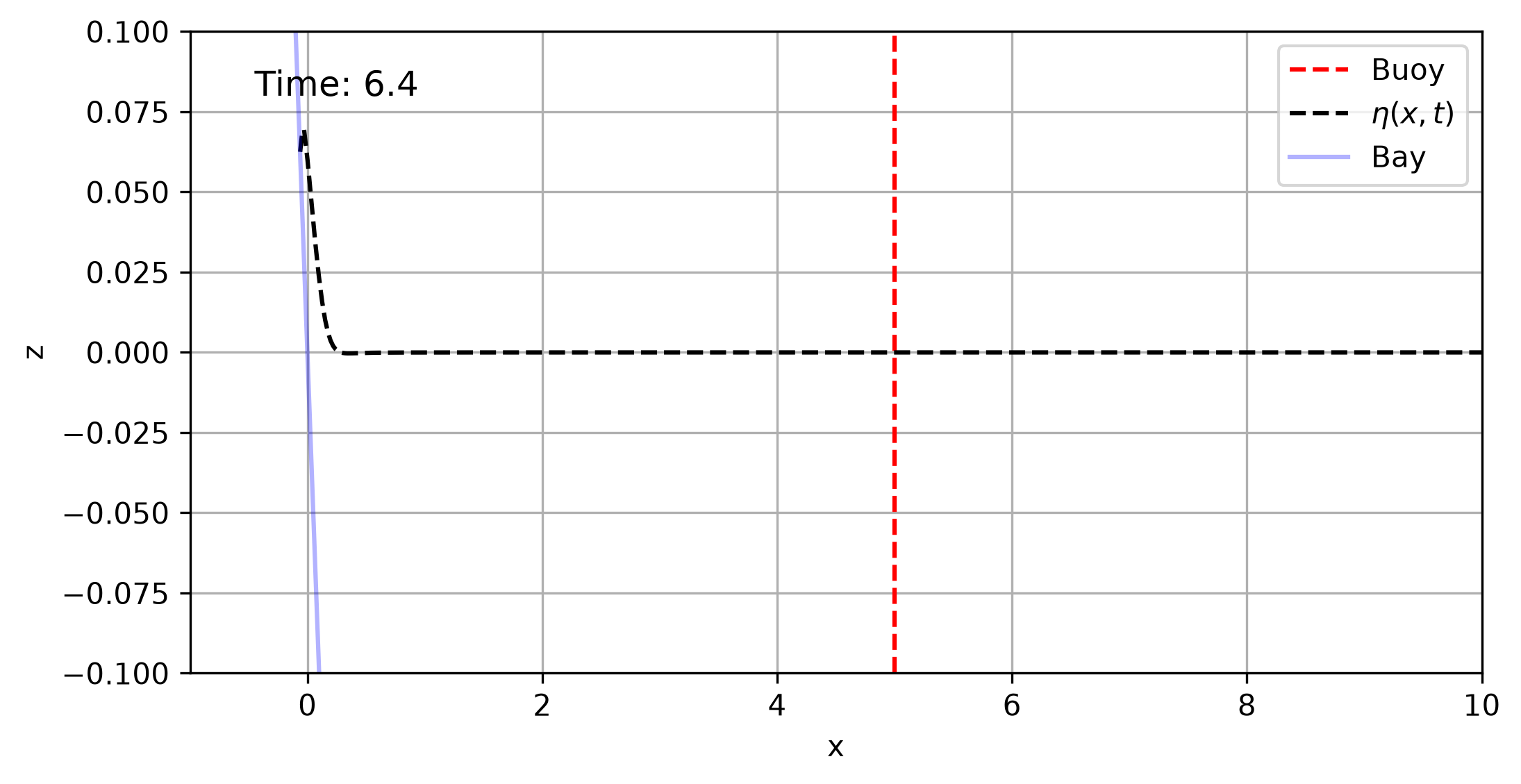}
  \caption{$t = 6.43$}
\end{subfigure}%

\begin{subfigure}{0.45\textwidth}
  \centering
  \includegraphics[width=\linewidth]{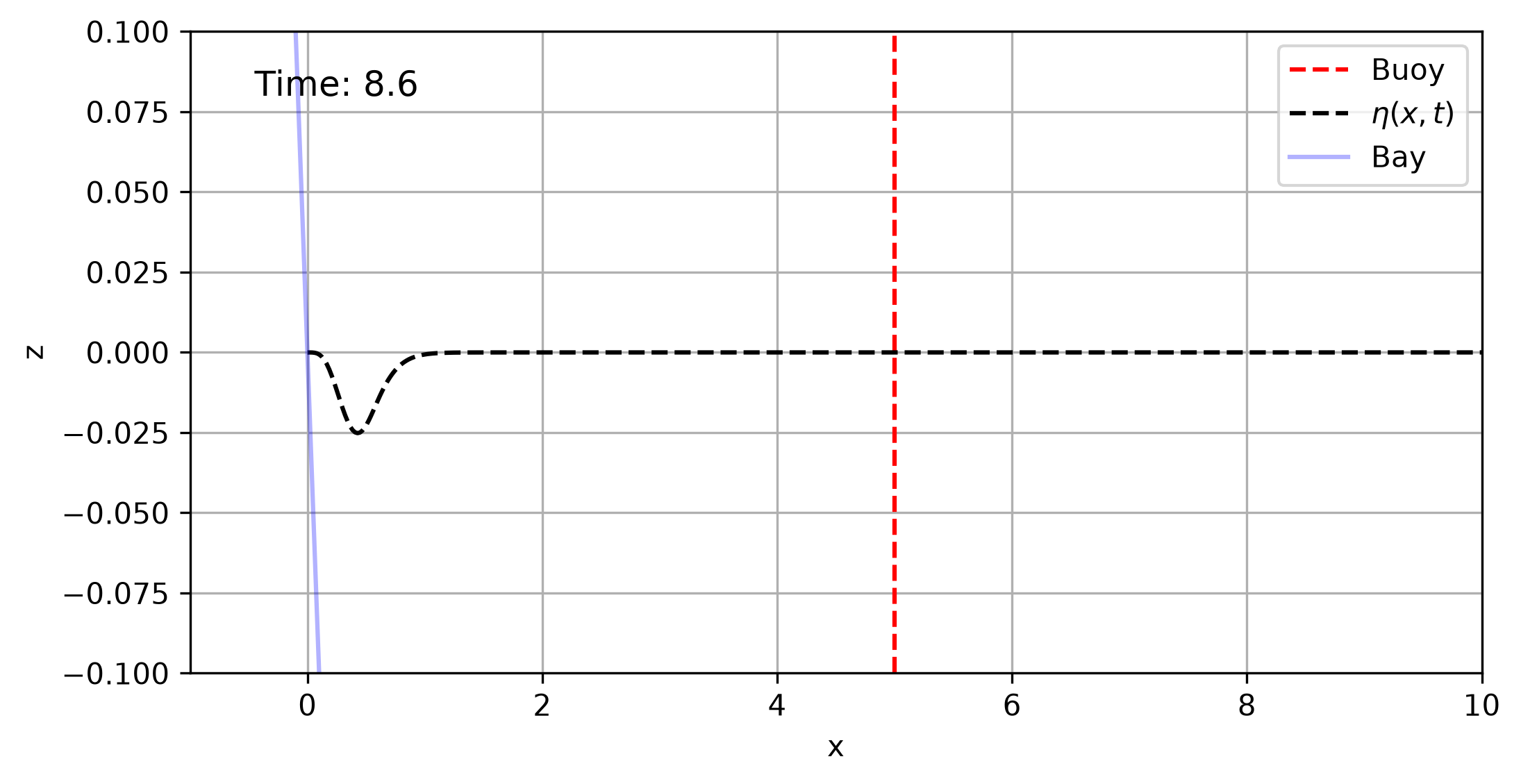}
  \caption{$t = 8.57$}
\end{subfigure}%
\begin{subfigure}{0.45\textwidth}
  \centering
  \includegraphics[width=\linewidth]{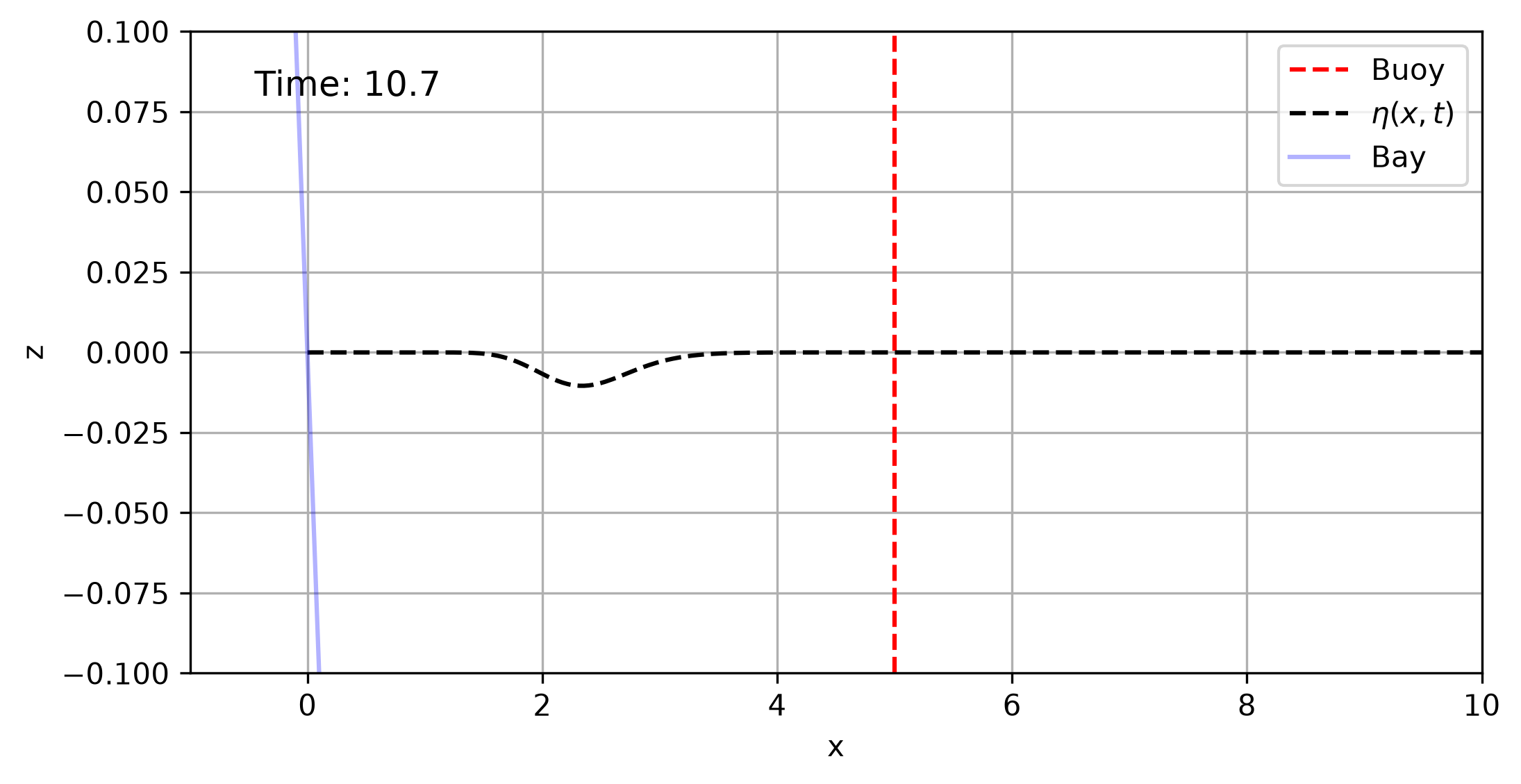}
  \caption{$t = 10.71$}
\end{subfigure}%

\begin{subfigure}{0.45\textwidth}
  \centering
  \includegraphics[width=\linewidth]{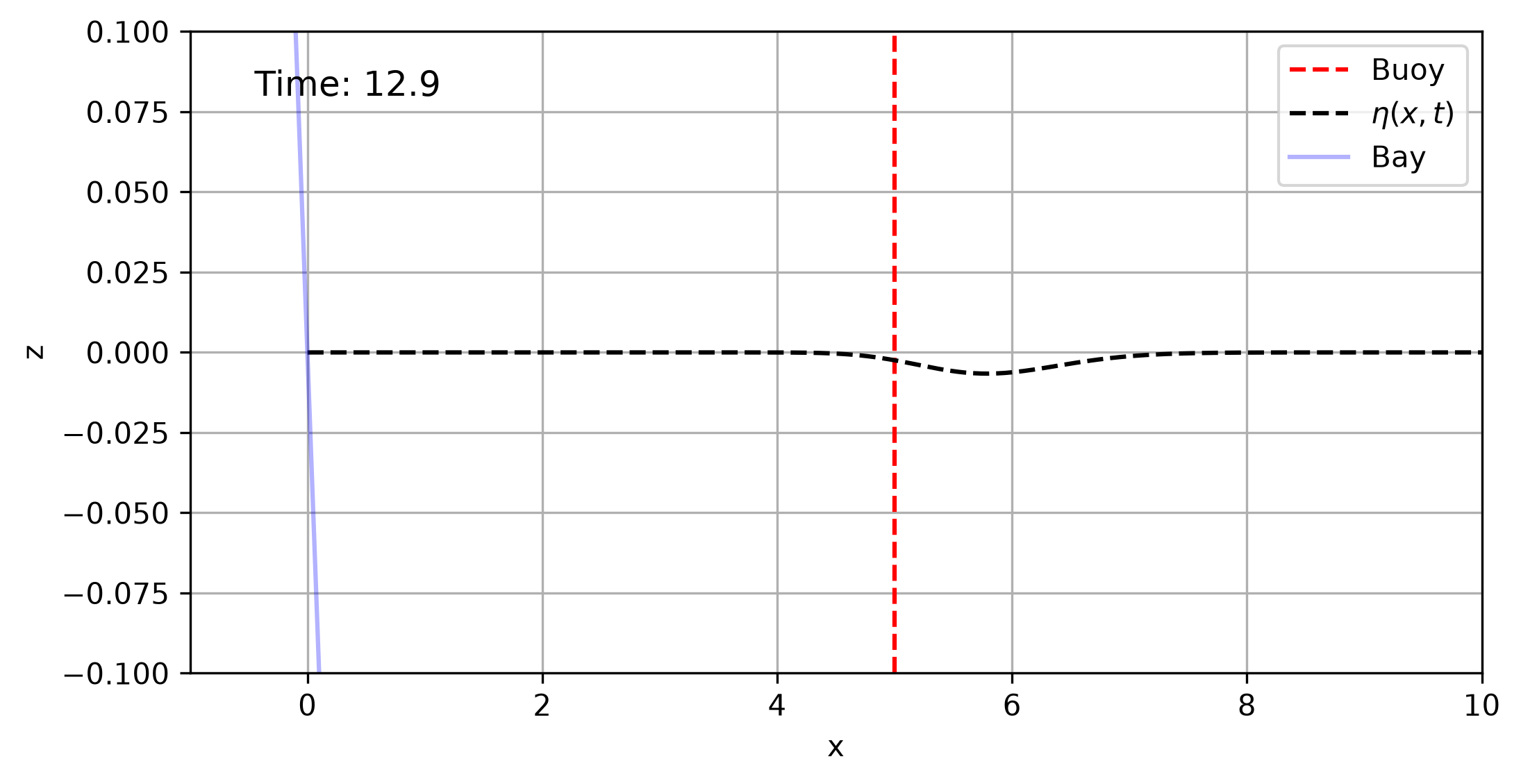}
  \caption{$t = 12.86$}
\end{subfigure}%
\begin{subfigure}{0.45\textwidth}
  \centering
  \includegraphics[width=\linewidth]{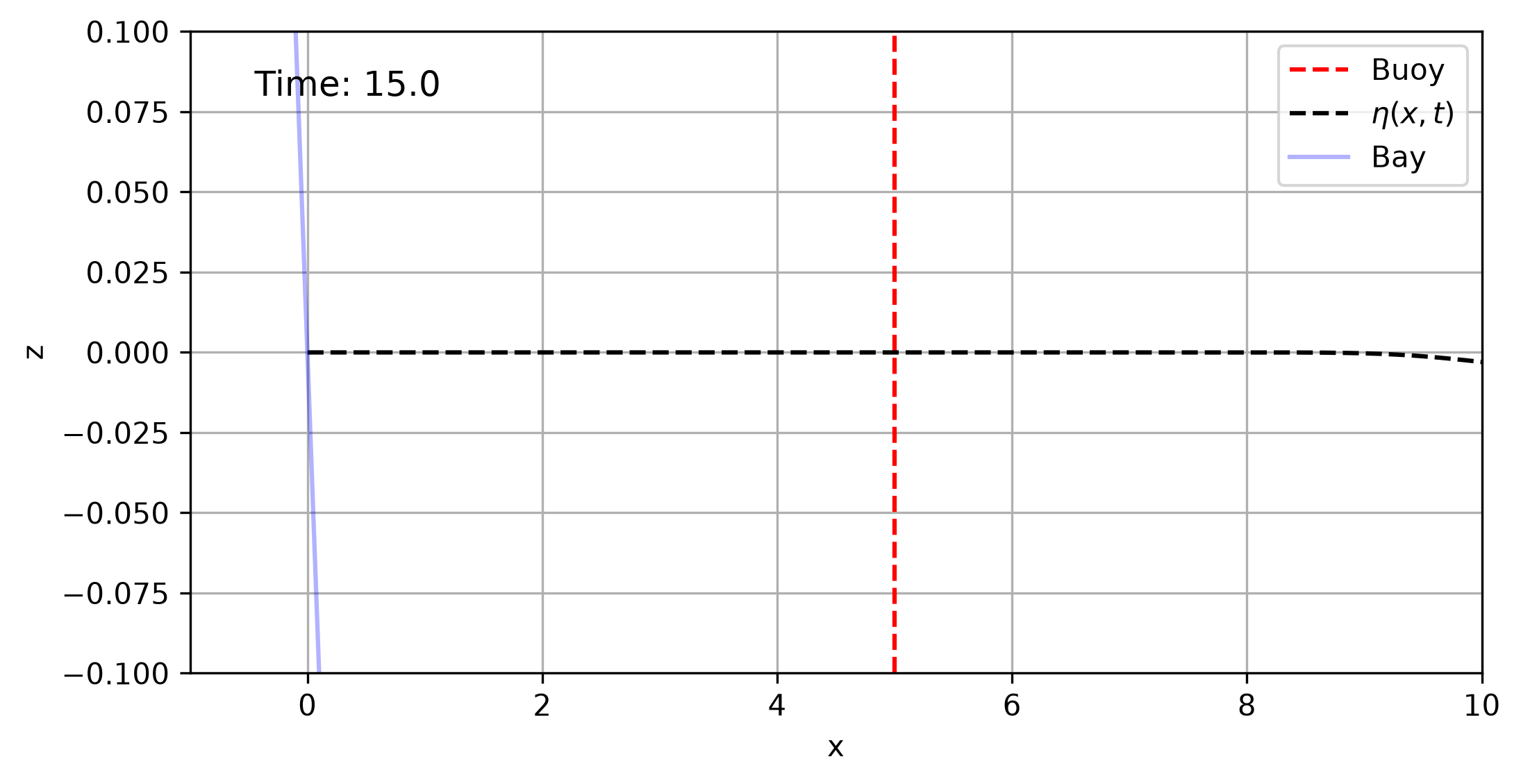}
  \caption{$t = 15.0$}
\end{subfigure}%

\caption{Evolution of Gaussian initial conditions.}
\label{fig:gauss_all}
\end{figure}

\begin{figure}
\centering
\begin{subfigure}{0.45\textwidth}
  \centering
  \includegraphics[width=\linewidth]{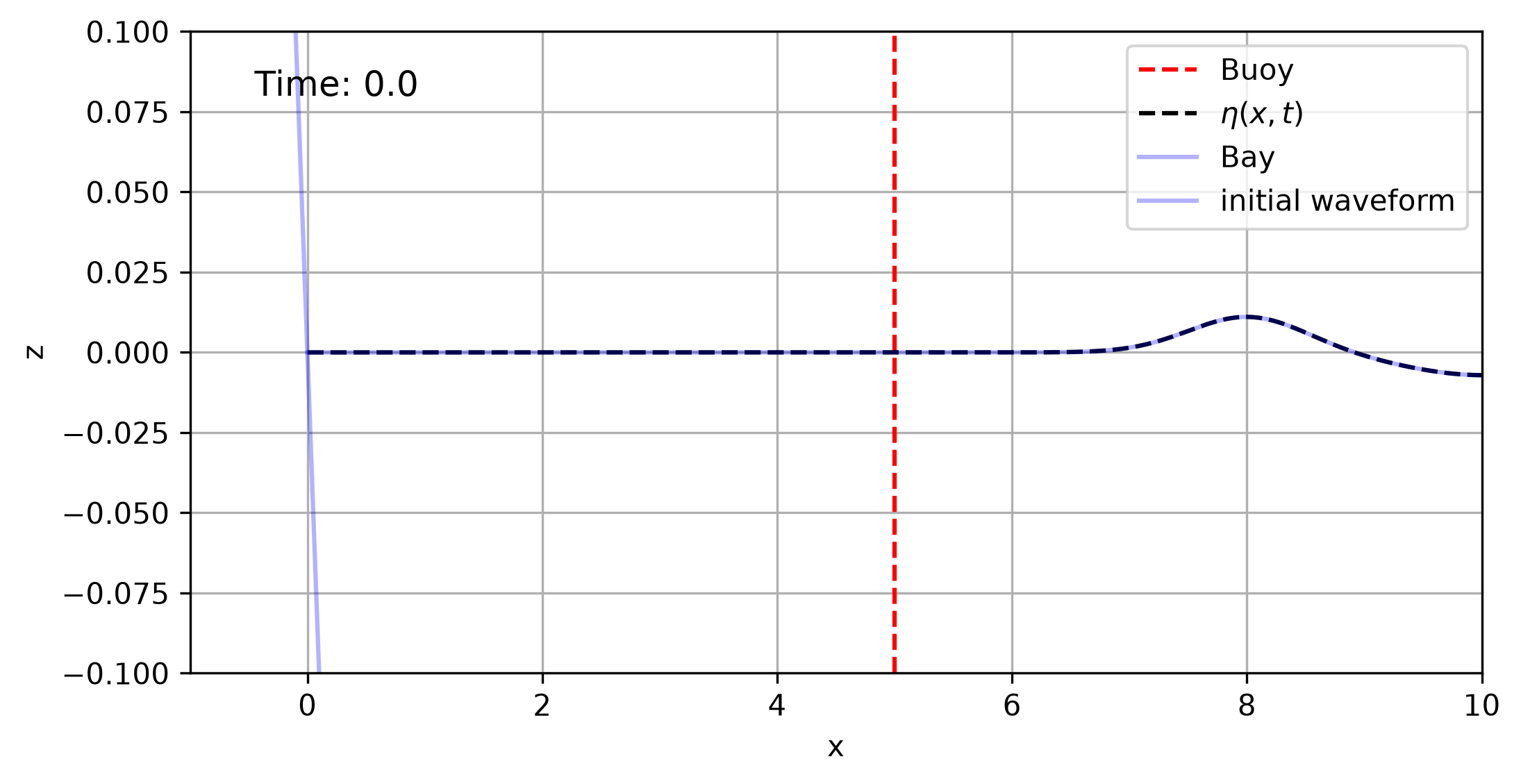}
  \caption{$t = 0.0$}
\end{subfigure}%
\begin{subfigure}{0.45\textwidth}
  \centering
  \includegraphics[width=\linewidth]{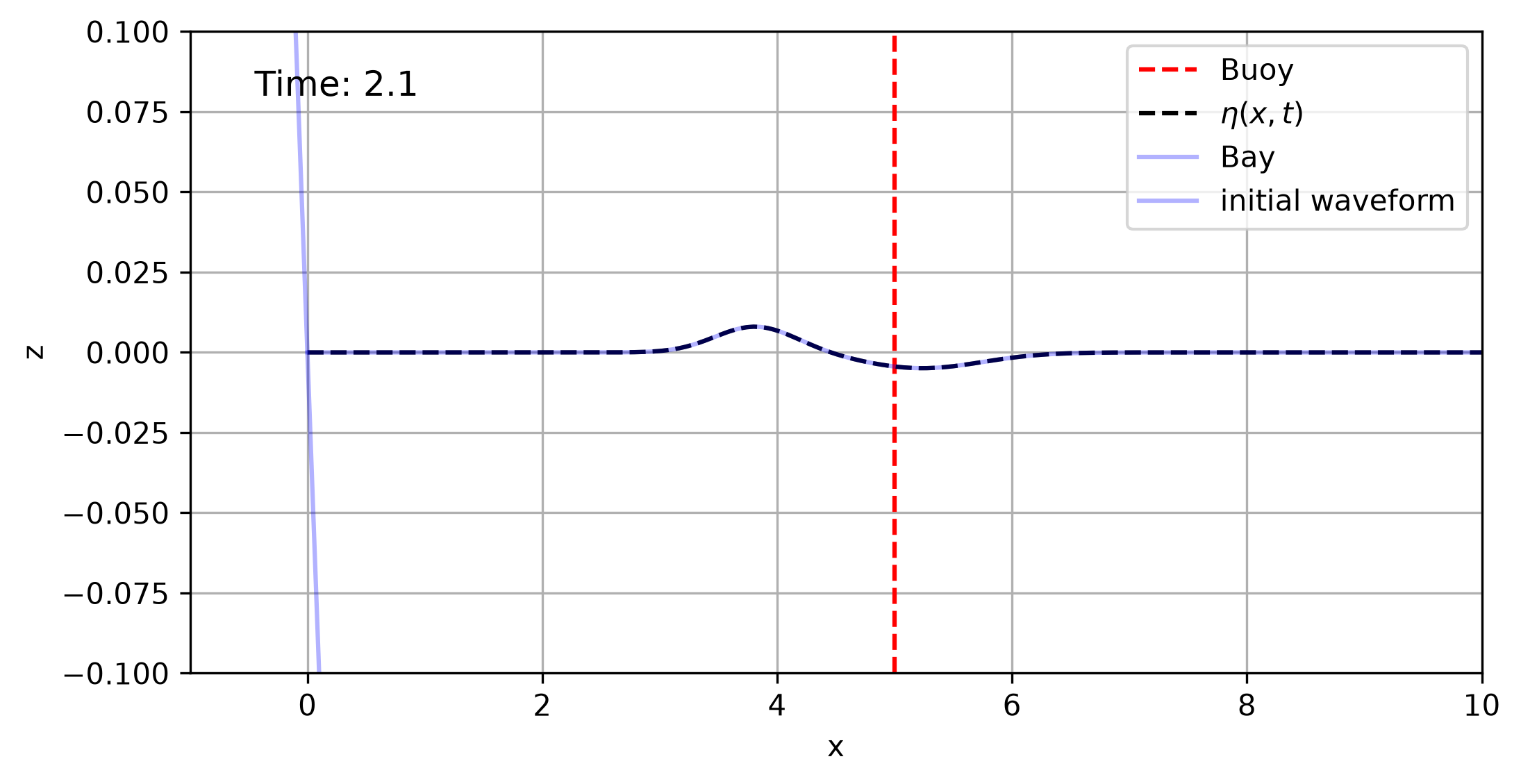}
  \caption{$t = 2.14$}
\end{subfigure}%

\begin{subfigure}{0.45\textwidth}
  \centering
  \includegraphics[width=\linewidth]{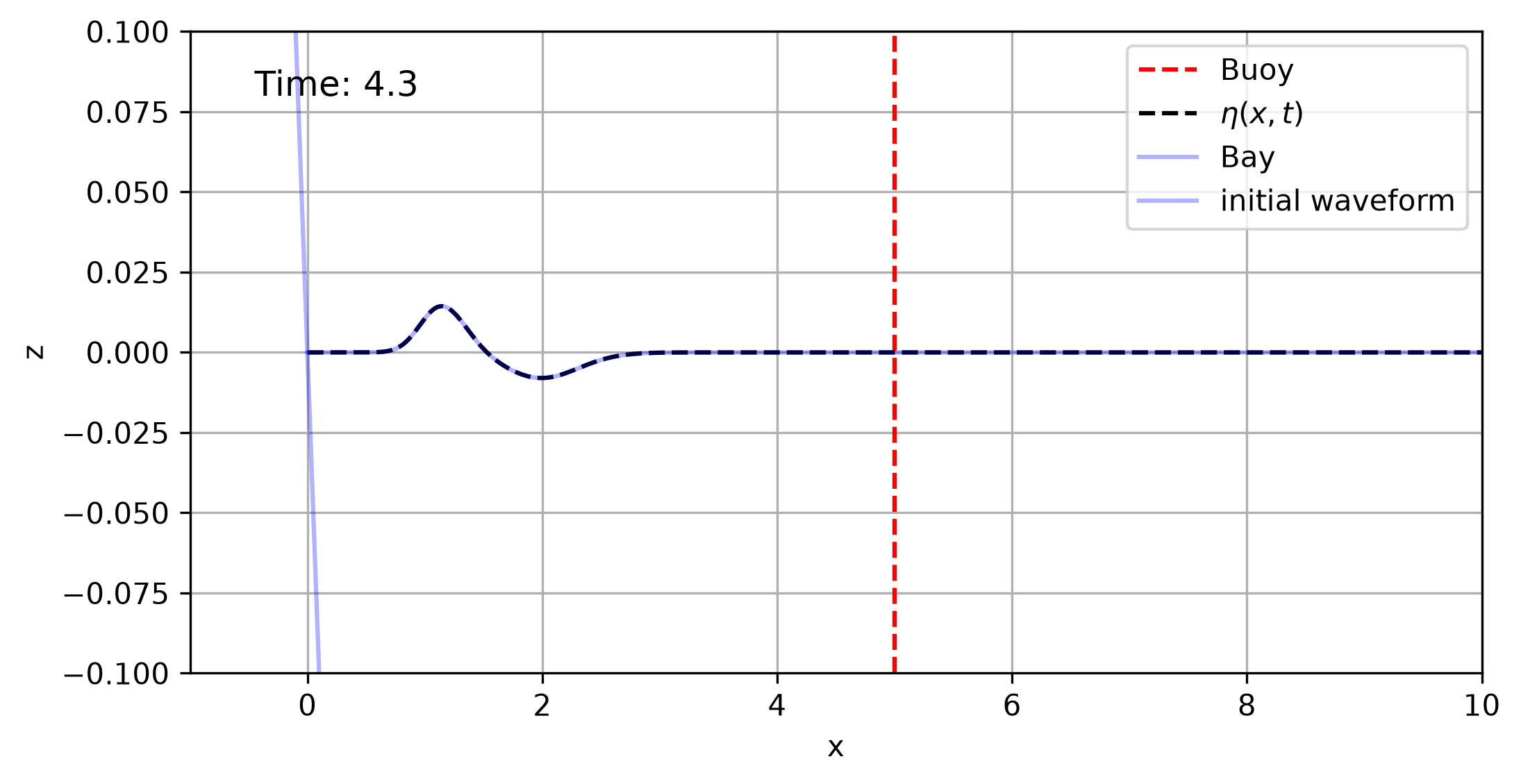}
  \caption{$t = 4.29$}
\end{subfigure}%
\begin{subfigure}{0.45\textwidth}
  \centering
  \includegraphics[width=\linewidth]{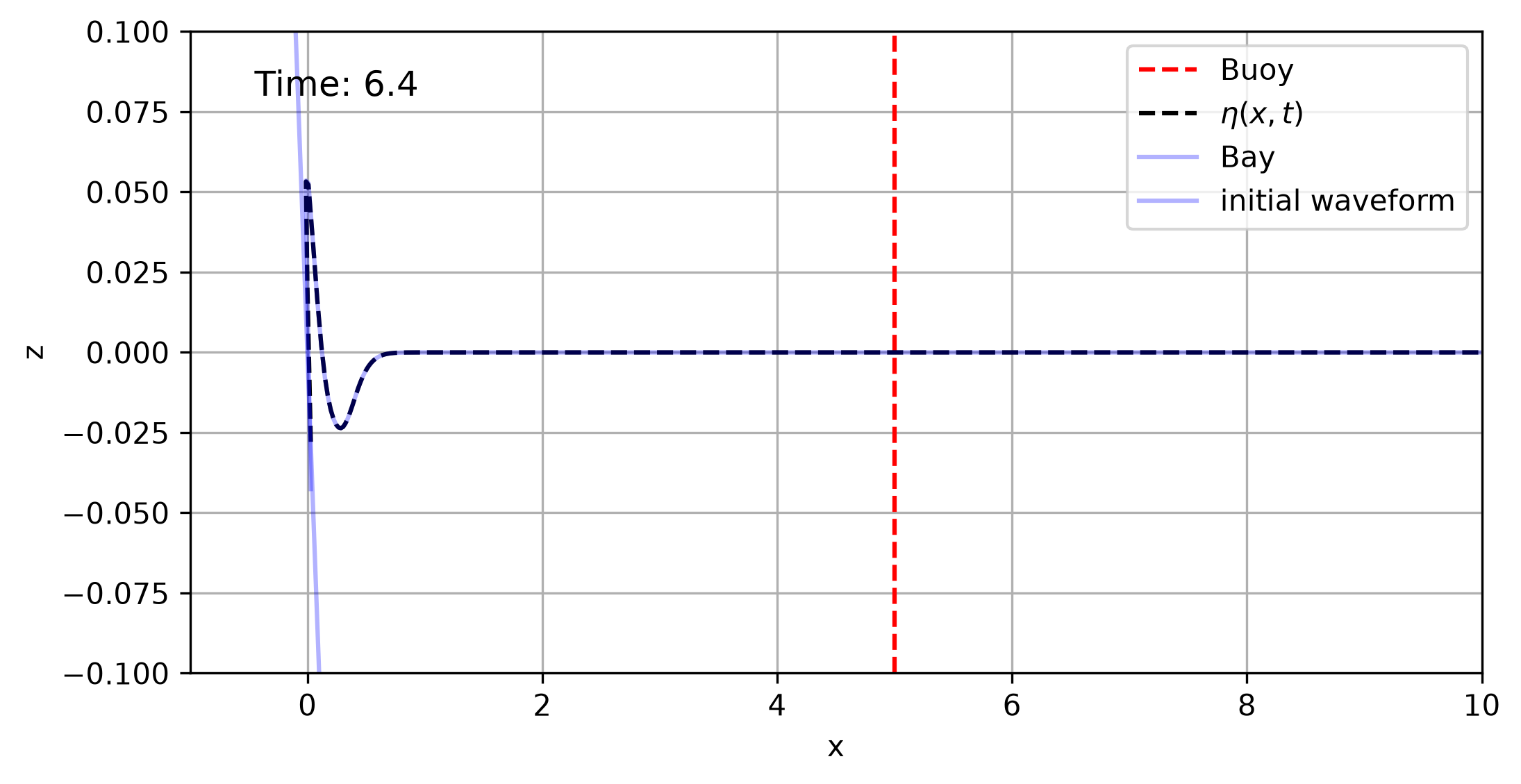}
  \caption{$t = 6.43$}
\end{subfigure}%

\begin{subfigure}{0.45\textwidth}
  \centering
  \includegraphics[width=\linewidth]{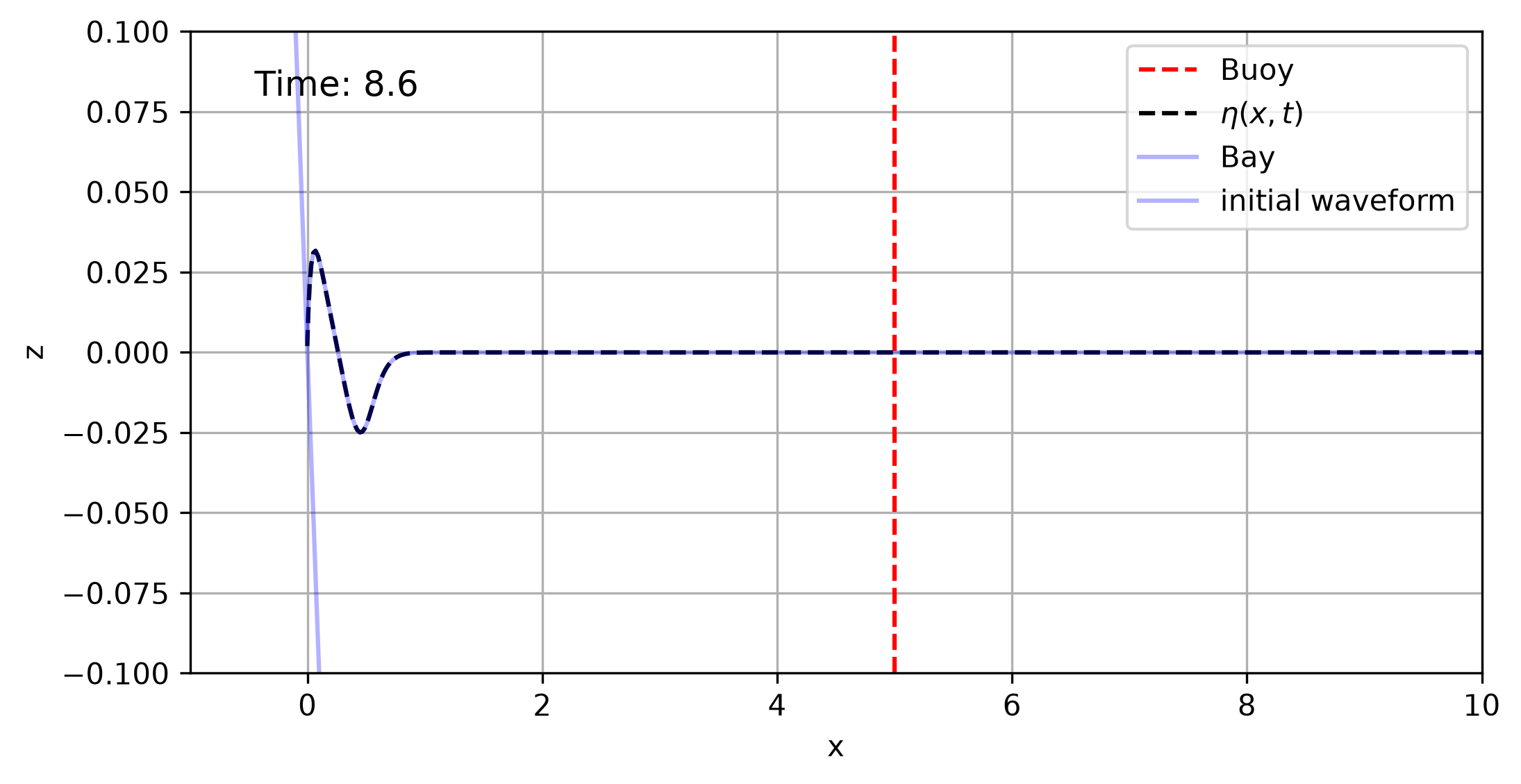}
  \caption{$t = 8.57$}
\end{subfigure}%
\begin{subfigure}{0.45\textwidth}
  \centering
  \includegraphics[width=\linewidth]{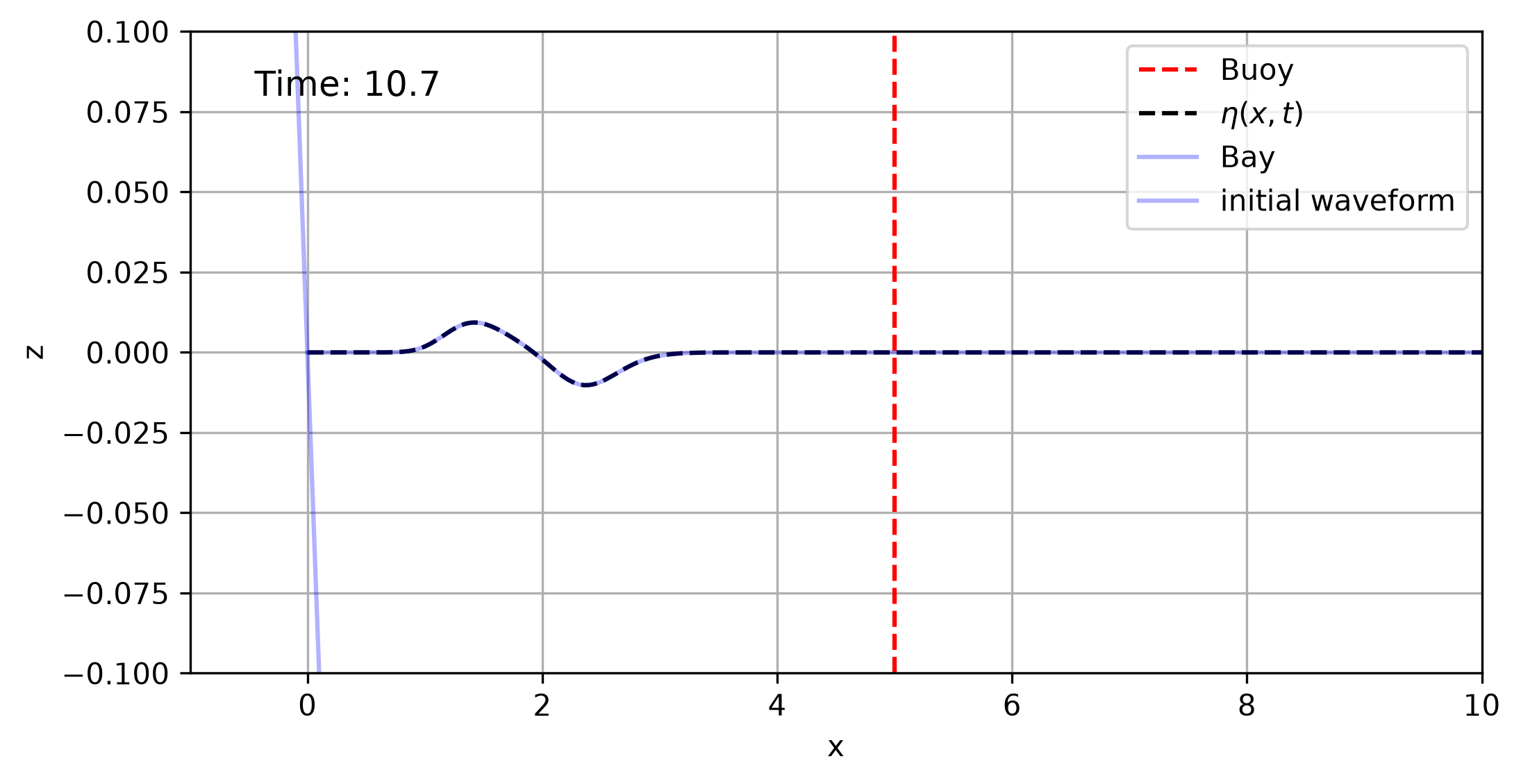}
  \caption{$t = 10.71$}
\end{subfigure}%

\begin{subfigure}{0.45\textwidth}
  \centering
  \includegraphics[width=\linewidth]{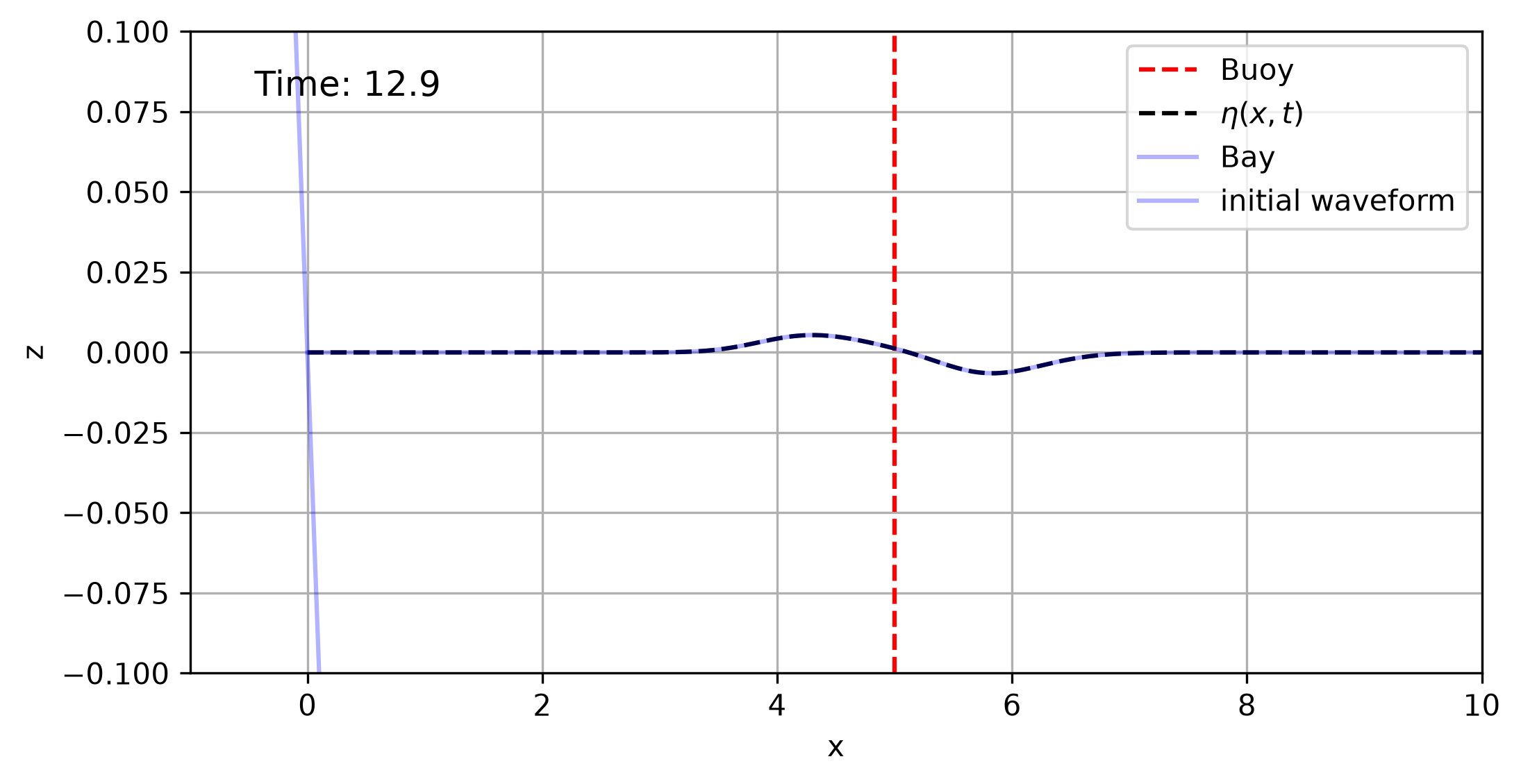}
  \caption{$t = 12.86$}
\end{subfigure}%
\begin{subfigure}{0.45\textwidth}
  \centering
  \includegraphics[width=\linewidth]{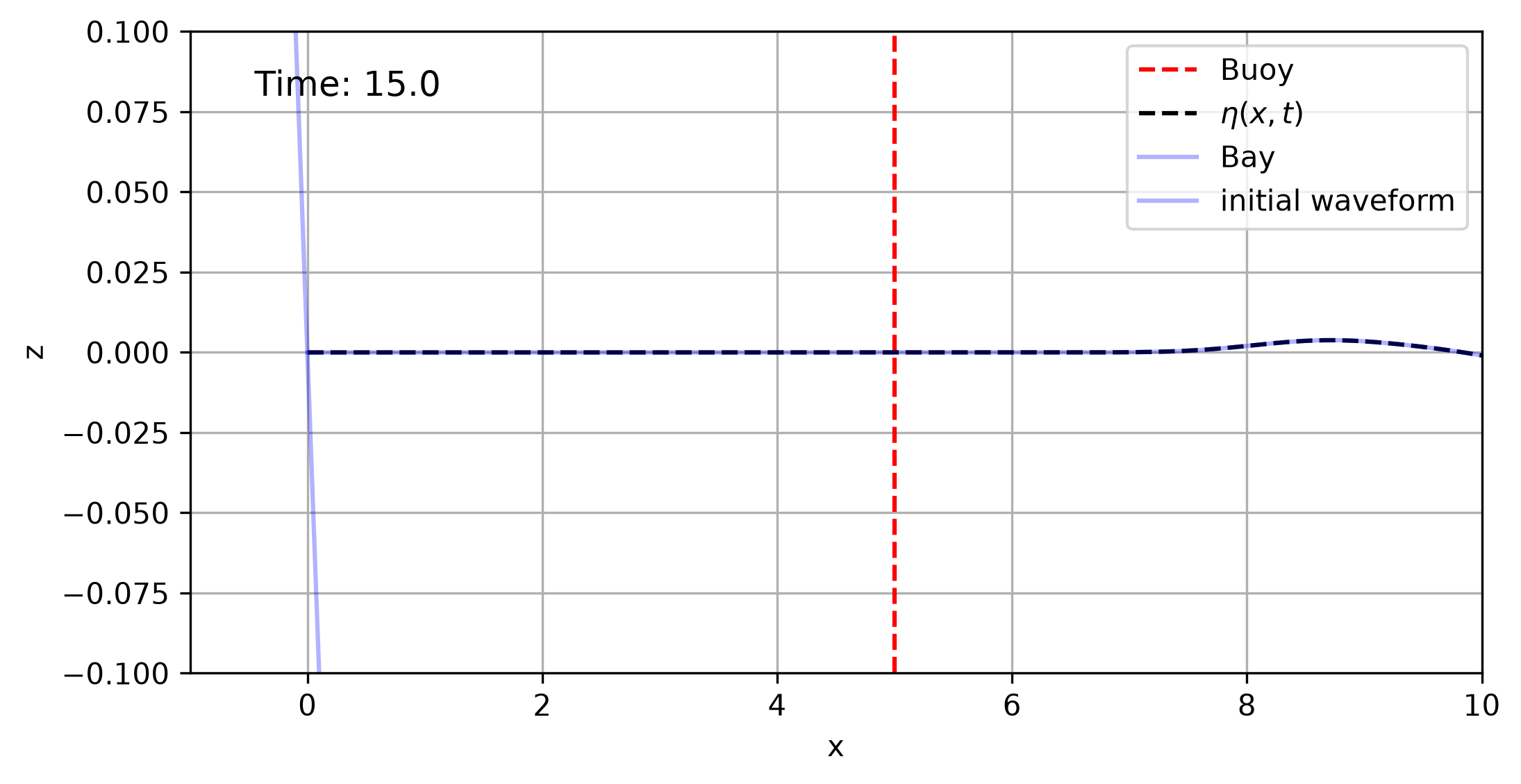}
  \caption{$t = 15.0$}
\end{subfigure}%

\caption{Evolution of N-wave initial conditions.}
\label{fig:n_wave_all}
\end{figure}

\begin{figure}
\centering
\begin{subfigure}{0.45\textwidth}
  \centering
  \includegraphics[width=\linewidth]{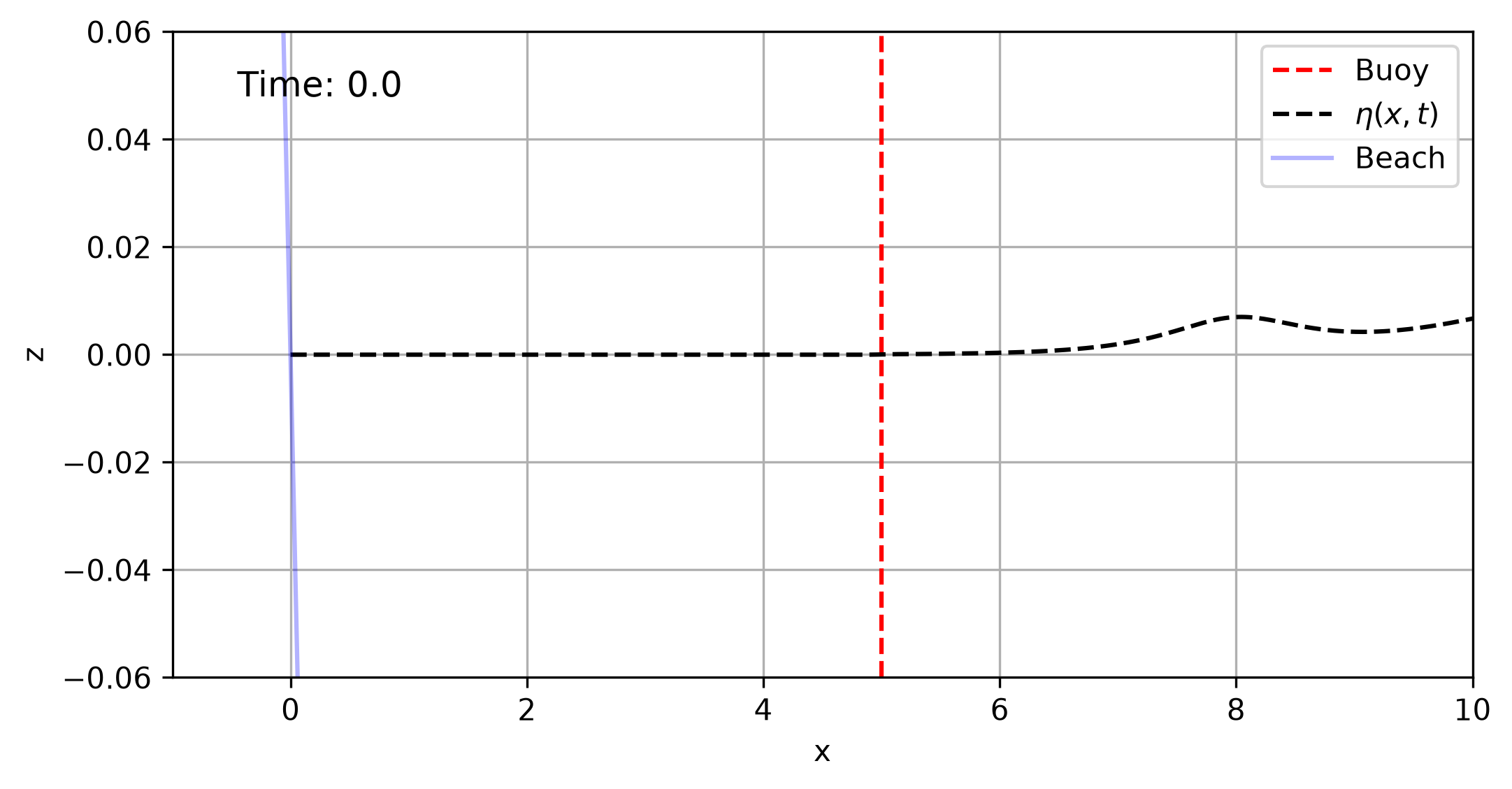}
  \caption{$t = 0.0$}
\end{subfigure}%
\begin{subfigure}{0.45\textwidth}
  \centering
  \includegraphics[width=\linewidth]{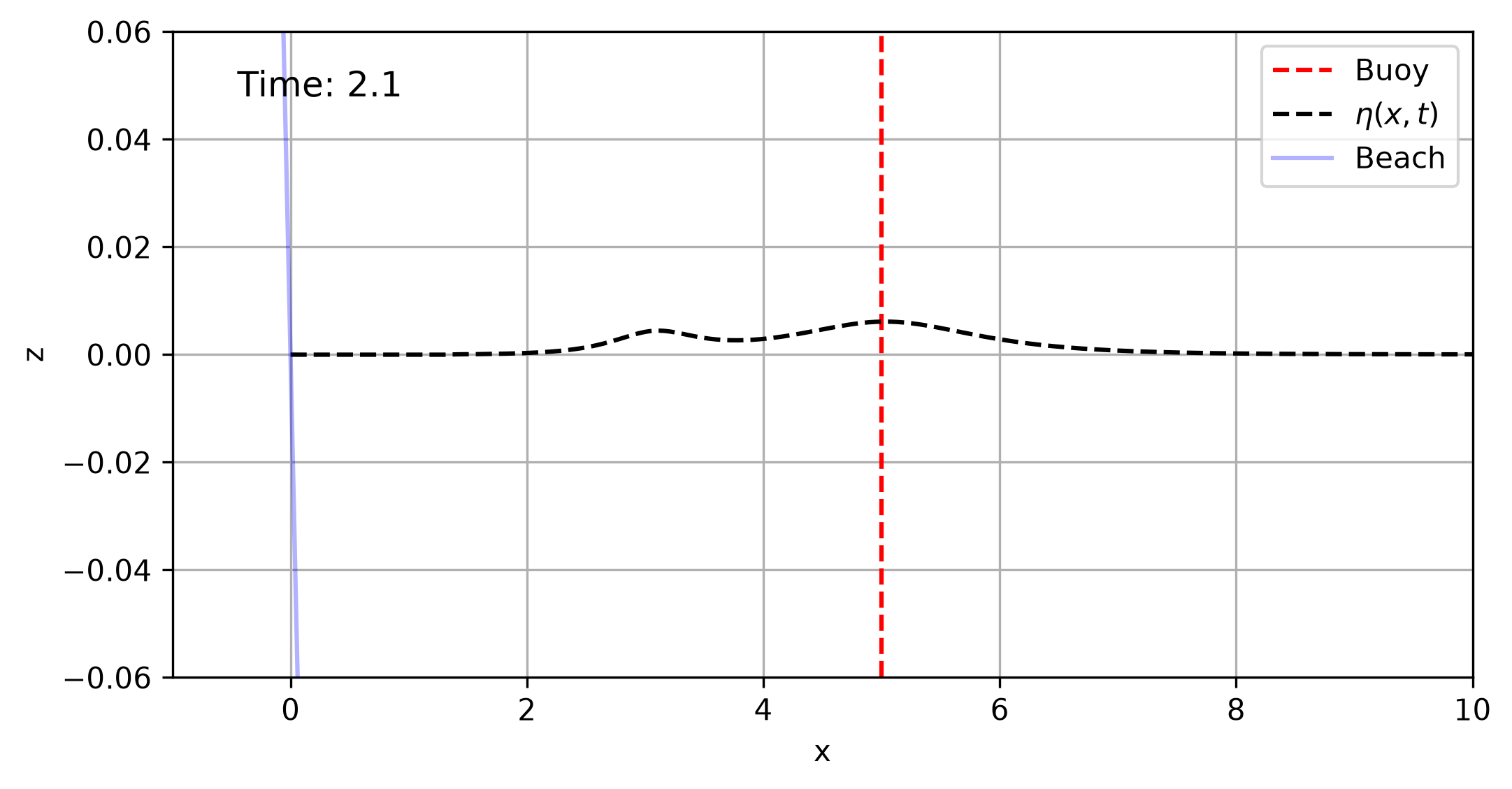}
  \caption{$t = 2.14$}
\end{subfigure}%

\begin{subfigure}{0.45\textwidth}
  \centering
  \includegraphics[width=\linewidth]{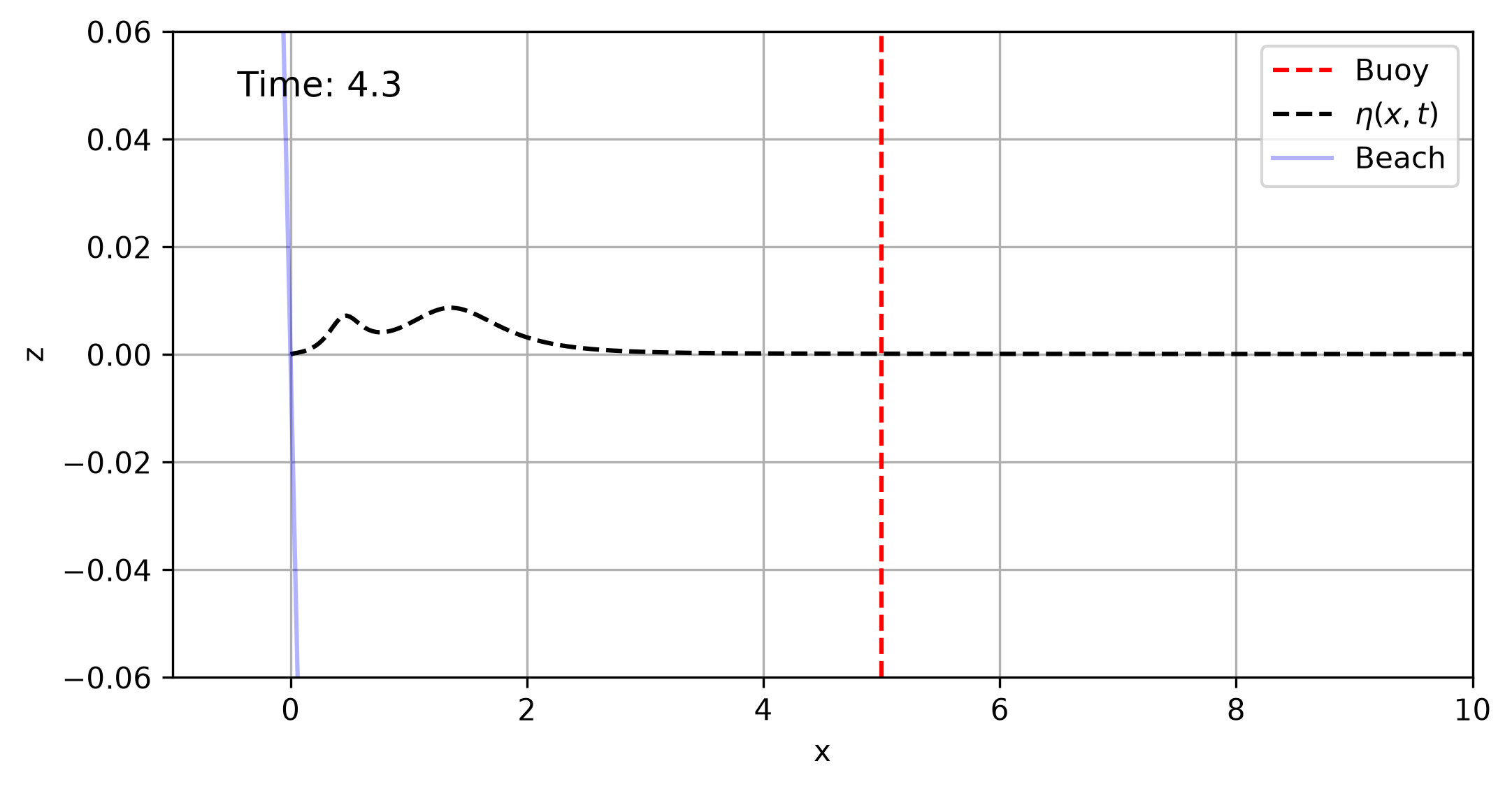}
  \caption{$t = 4.29$}
\end{subfigure}%
\begin{subfigure}{0.45\textwidth}
  \centering
  \includegraphics[width=\linewidth]{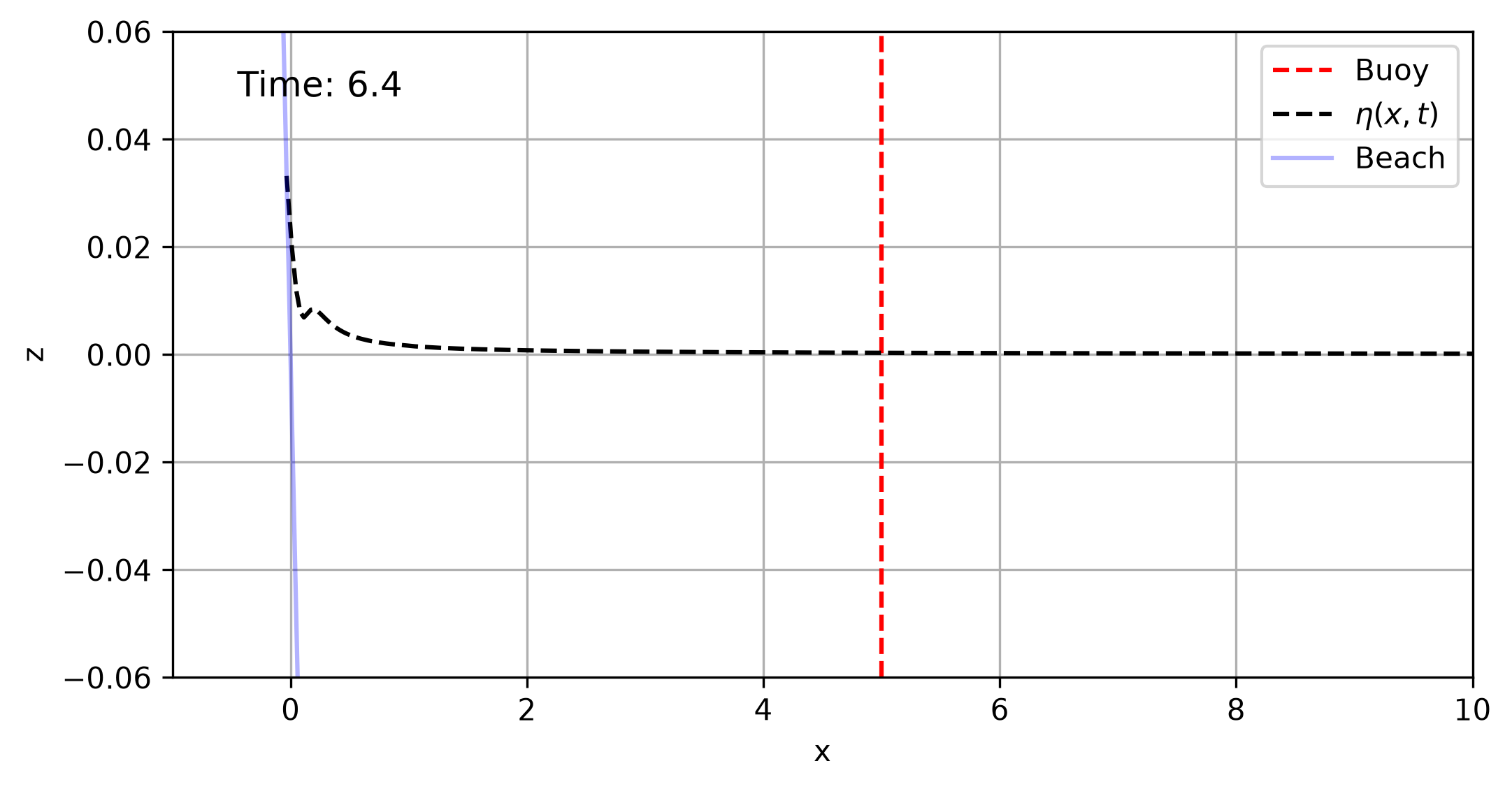}
  \caption{$t = 6.43$}
\end{subfigure}%

\begin{subfigure}{0.45\textwidth}
  \centering
  \includegraphics[width=\linewidth]{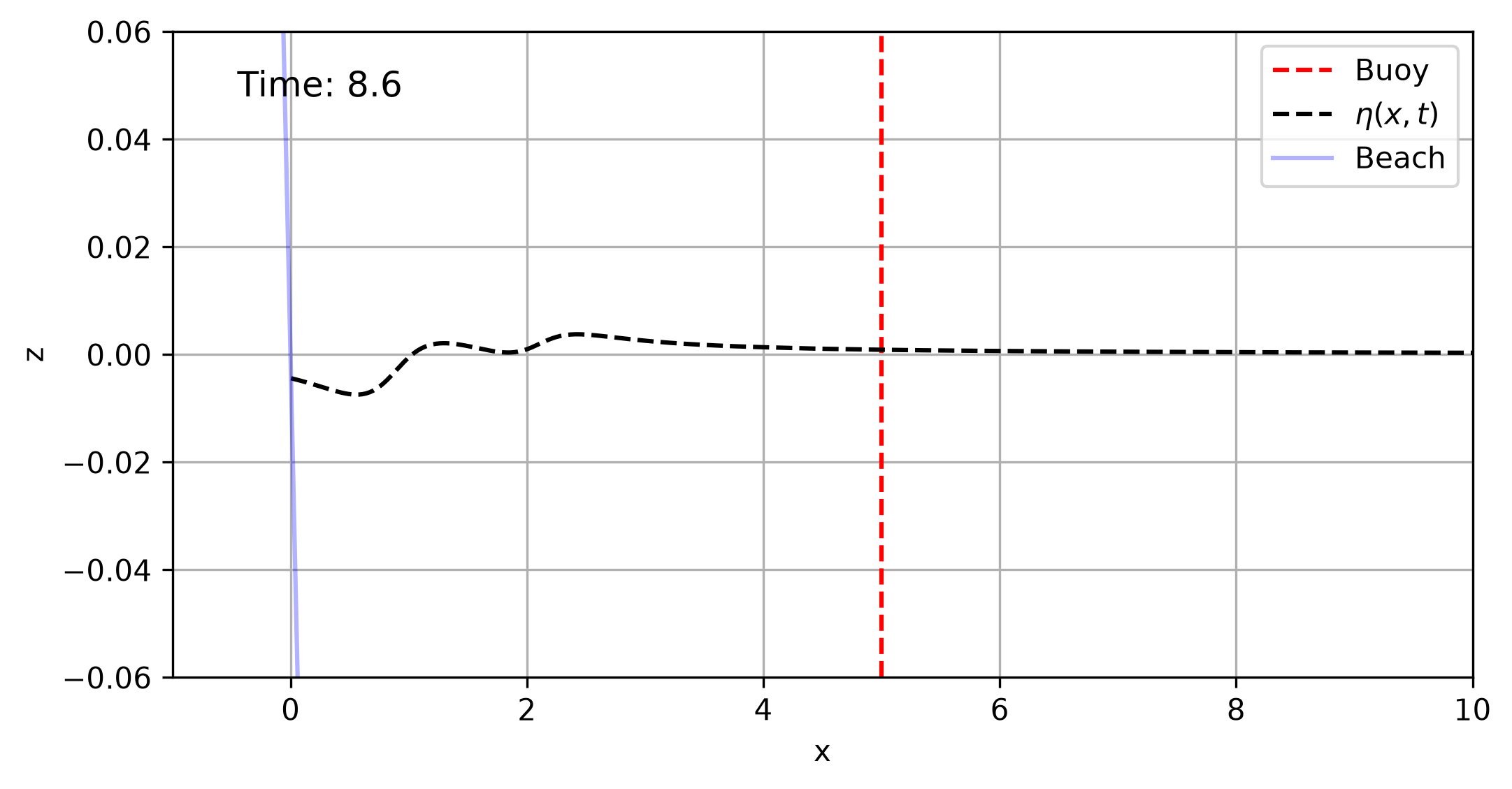}
  \caption{$t = 8.57$}
\end{subfigure}%
\begin{subfigure}{0.45\textwidth}
  \centering
  \includegraphics[width=\linewidth]{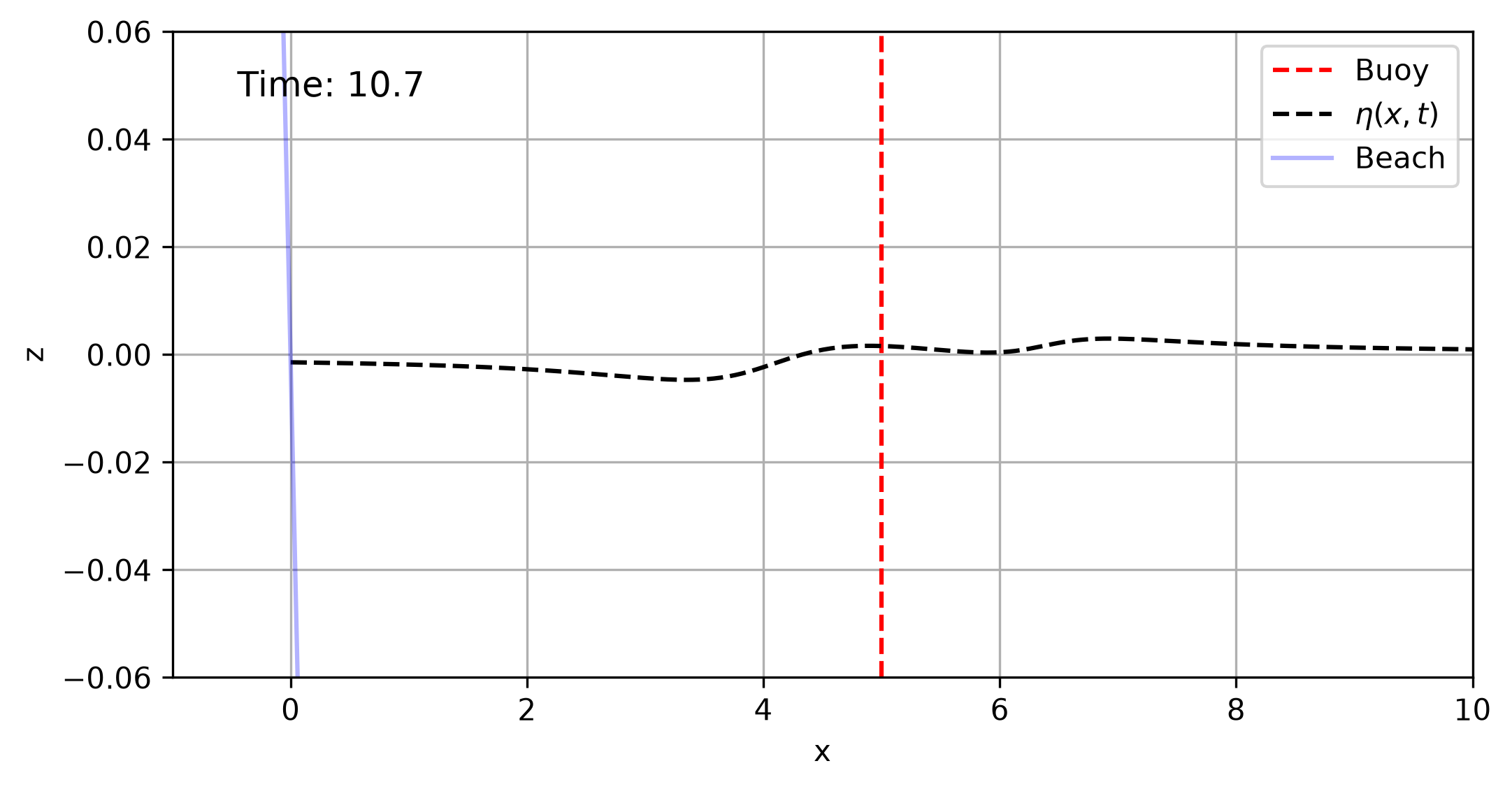}
  \caption{$t = 10.71$}
\end{subfigure}%

\begin{subfigure}{0.45\textwidth}
  \centering
  \includegraphics[width=\linewidth]{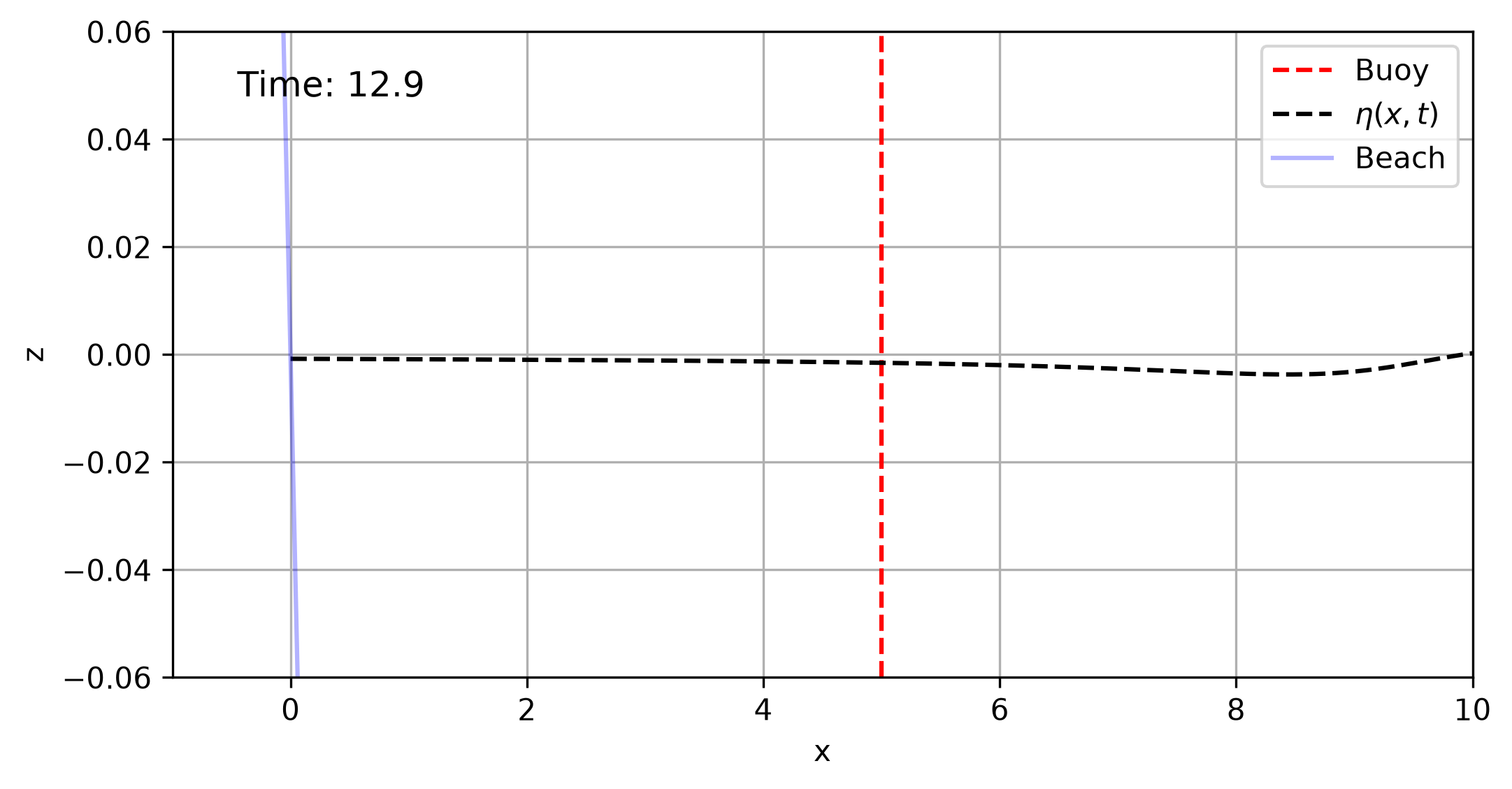}
  \caption{$t = 12.86$}
\end{subfigure}%
\begin{subfigure}{0.45\textwidth}
  \centering
  \includegraphics[width=\linewidth]{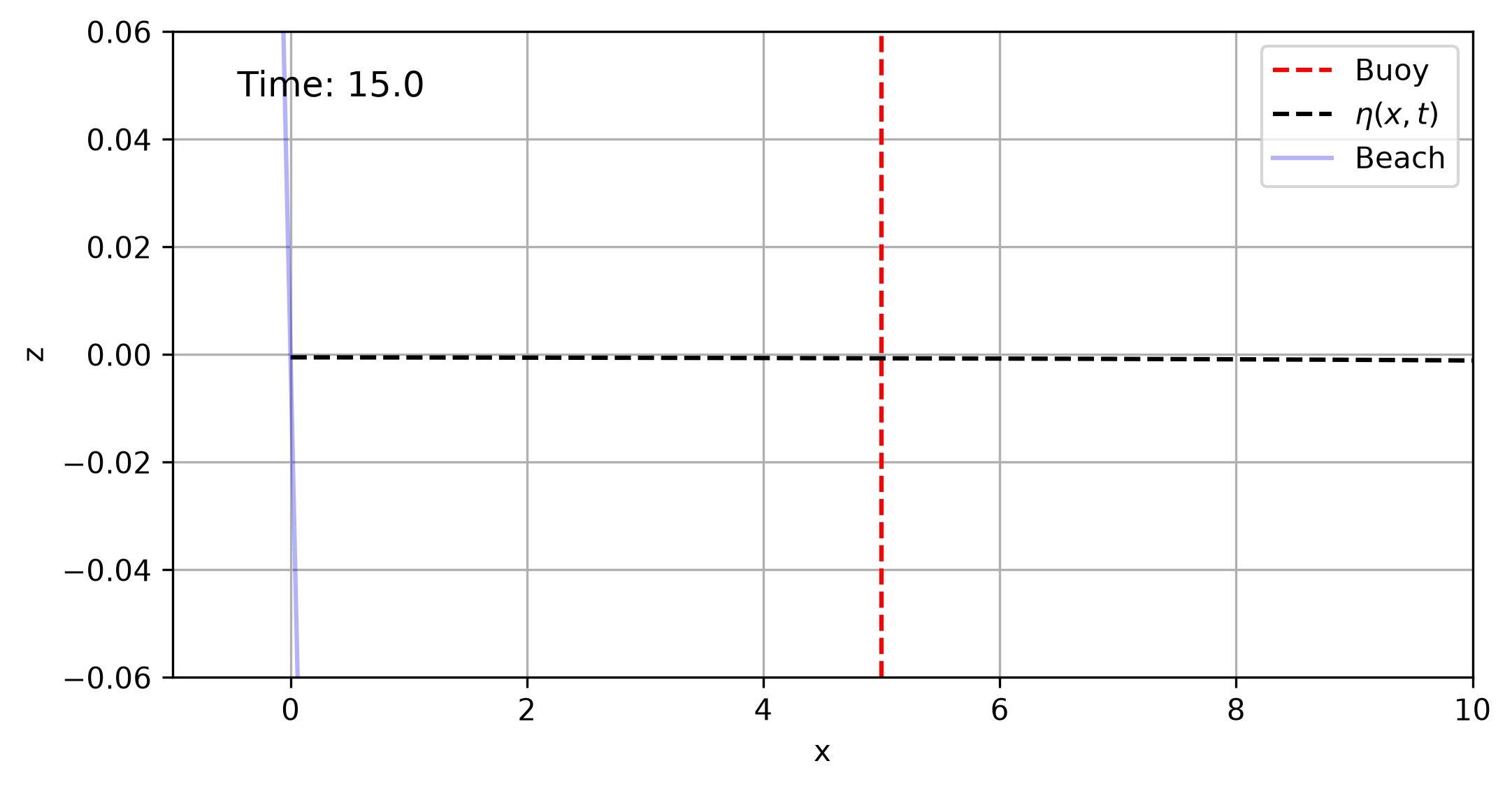}
  \caption{$t = 15.0$}
\end{subfigure}%

\caption{Evolution of double soliton initial conditions.}
\label{fig:soliton_all}
\end{figure}

\begin{figure}
    \centering
    \begin{subfigure}{.6\textwidth}
        \includegraphics[width=\linewidth]{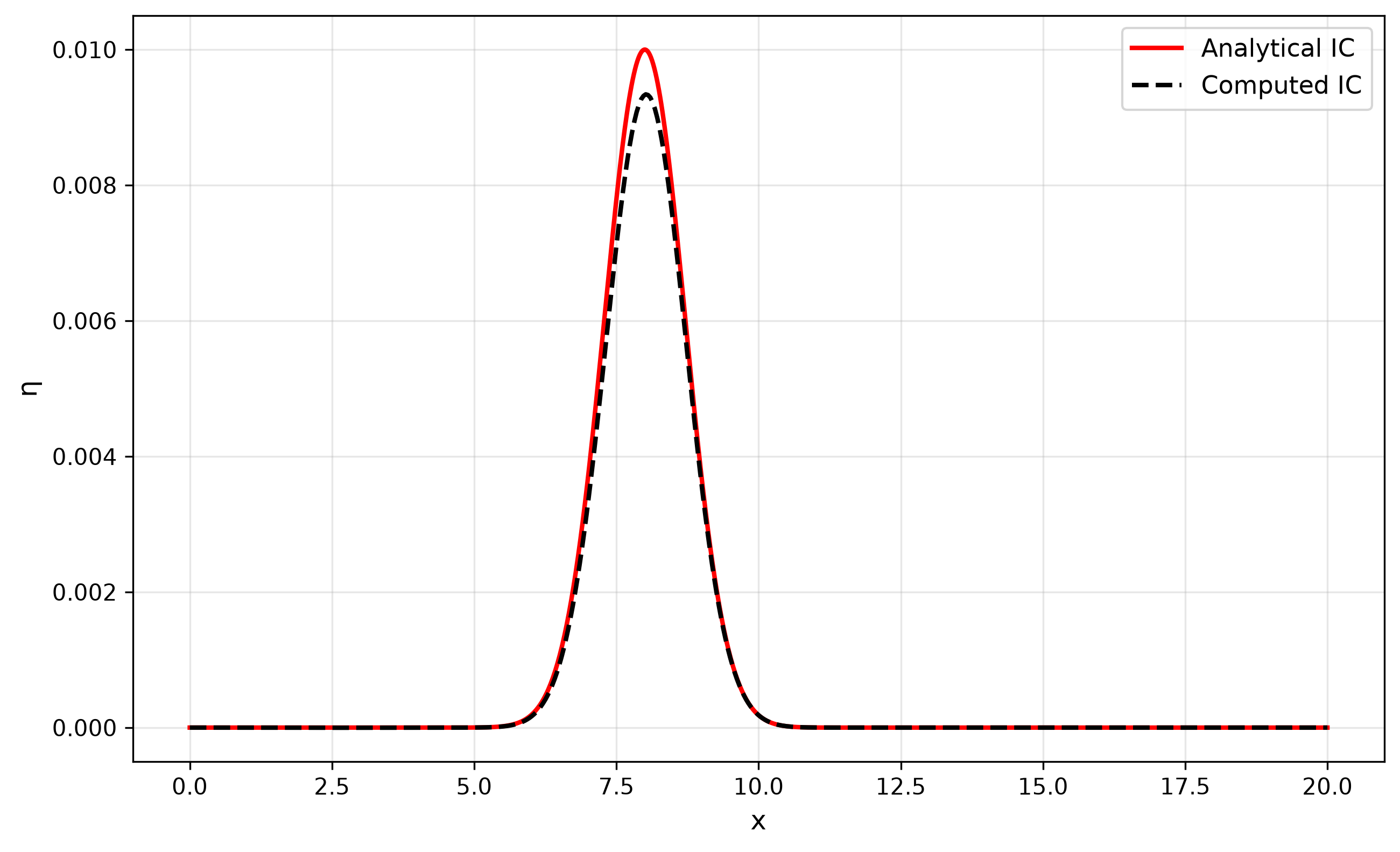}
    \end{subfigure}
    \begin{subfigure}{.6\textwidth}
        \includegraphics[width=\linewidth]{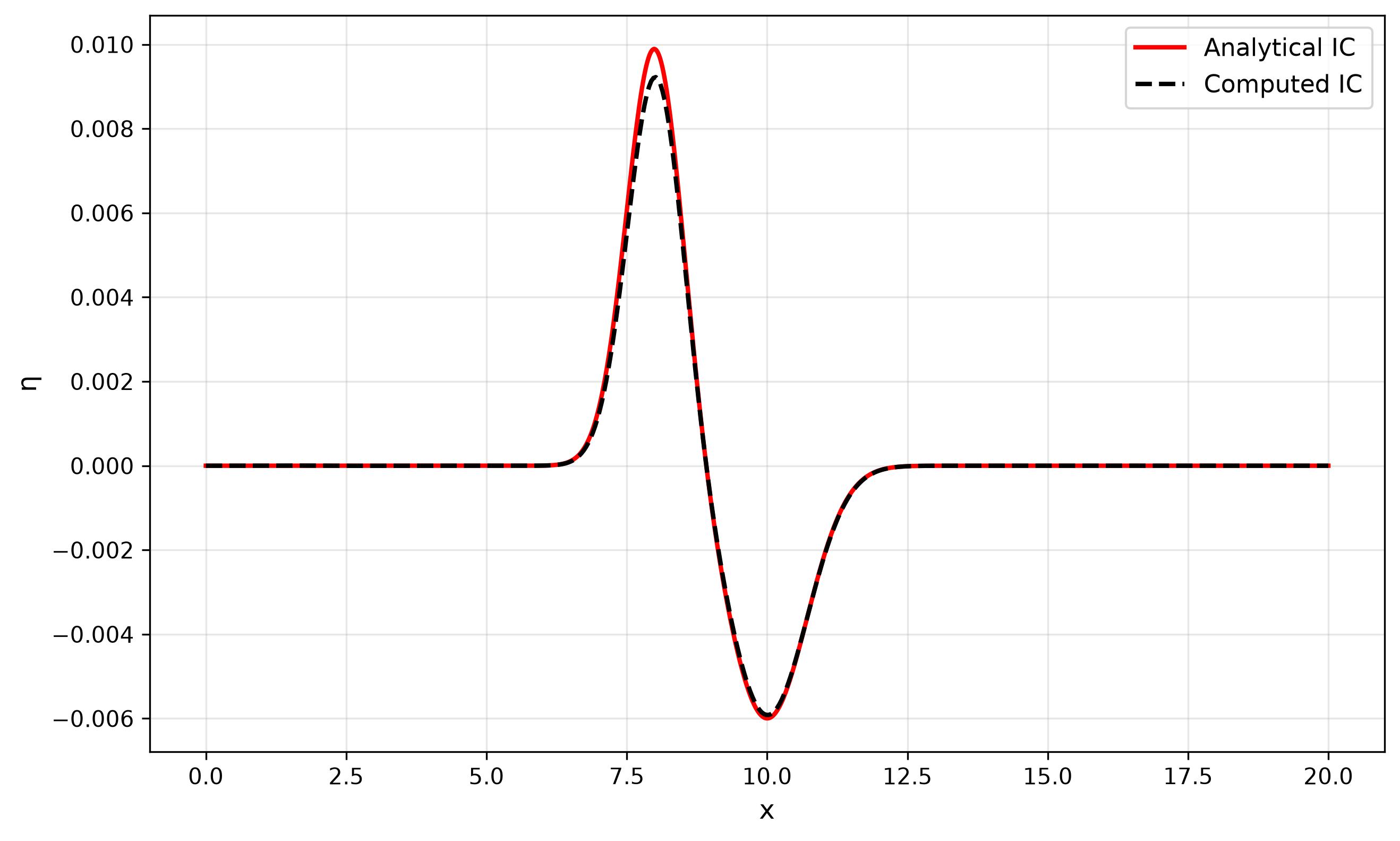}
    \end{subfigure}
    \begin{subfigure}{.6\textwidth}
        \includegraphics[width=\linewidth]{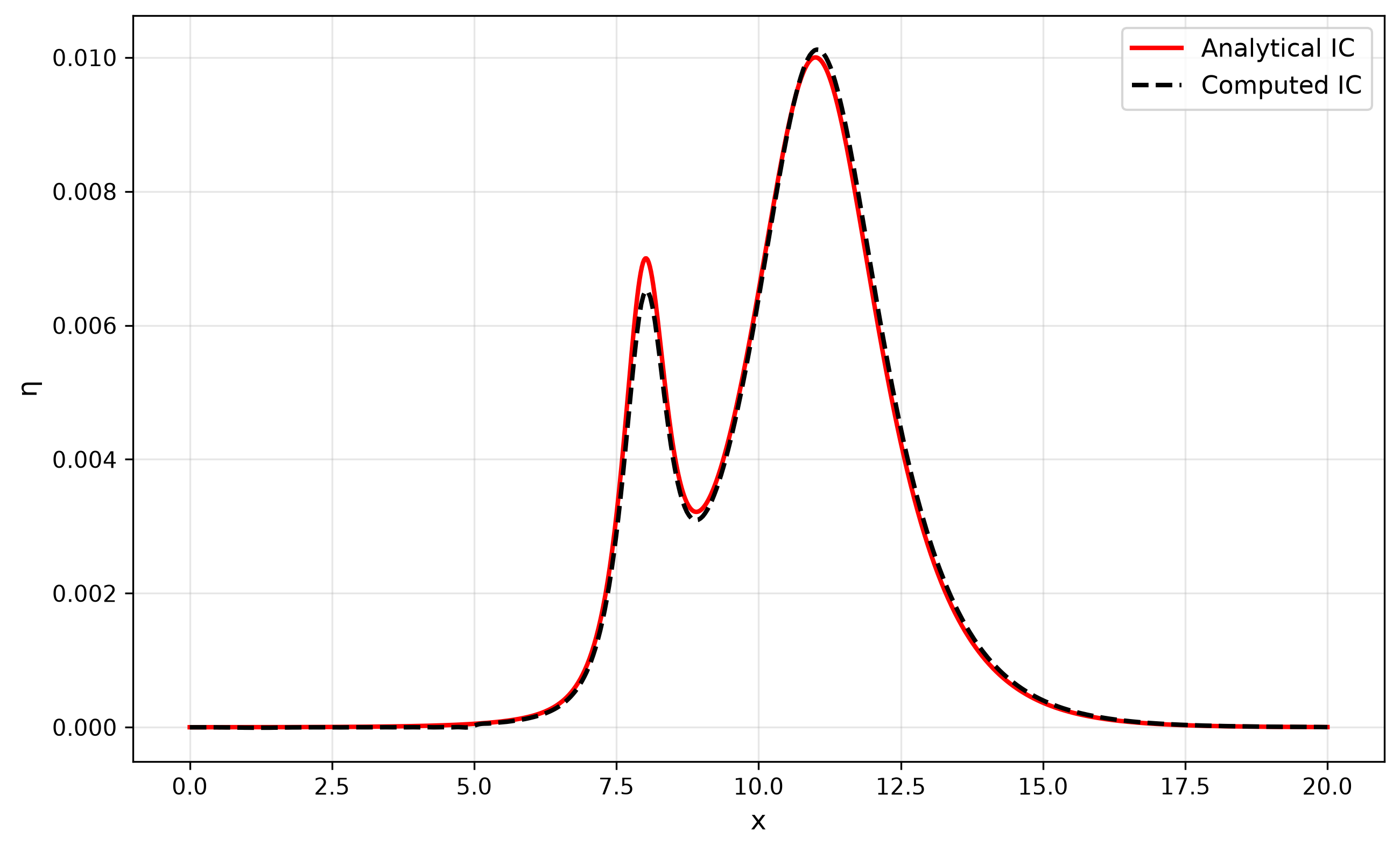}
    \end{subfigure}
    \caption{Comparison of initial conditions.}\label{fig:ICs}
\end{figure}

We consider three initial profiles together with zero initial velocity. They are a Gaussian pulse
\begin{equation}
    \eta_1 (x,0) = 0.01e^{-(x-8)^2},
\end{equation}
an N-wave
\begin{equation}
    \eta_2(x, 0) = 0.01e^{-2(x-8)^2}-0.006e^{-(x-10)^2},
\end{equation}
and a double soliton
\begin{equation}
    \eta_3(x, 0) = 0.01\sech (x-11) + 0.006\sech(2x-16).
\end{equation}
For the Gaussian pulse (Figure \ref{fig:gauss_all}) and the N-wave (Figure \ref{fig:n_wave_all}) we take \(m=2\) and for the double soliton (Figure \ref{fig:soliton_all}) we take \(m=\infty\). There is no particular reason for that, our code works well for all of these waves and many other waves, independently of \(m\). Figure \ref{fig:ICs} shows good agreement between the recovered and original initial conditions.

\begin{figure}
    \centering
    \includegraphics[width = .9\linewidth]{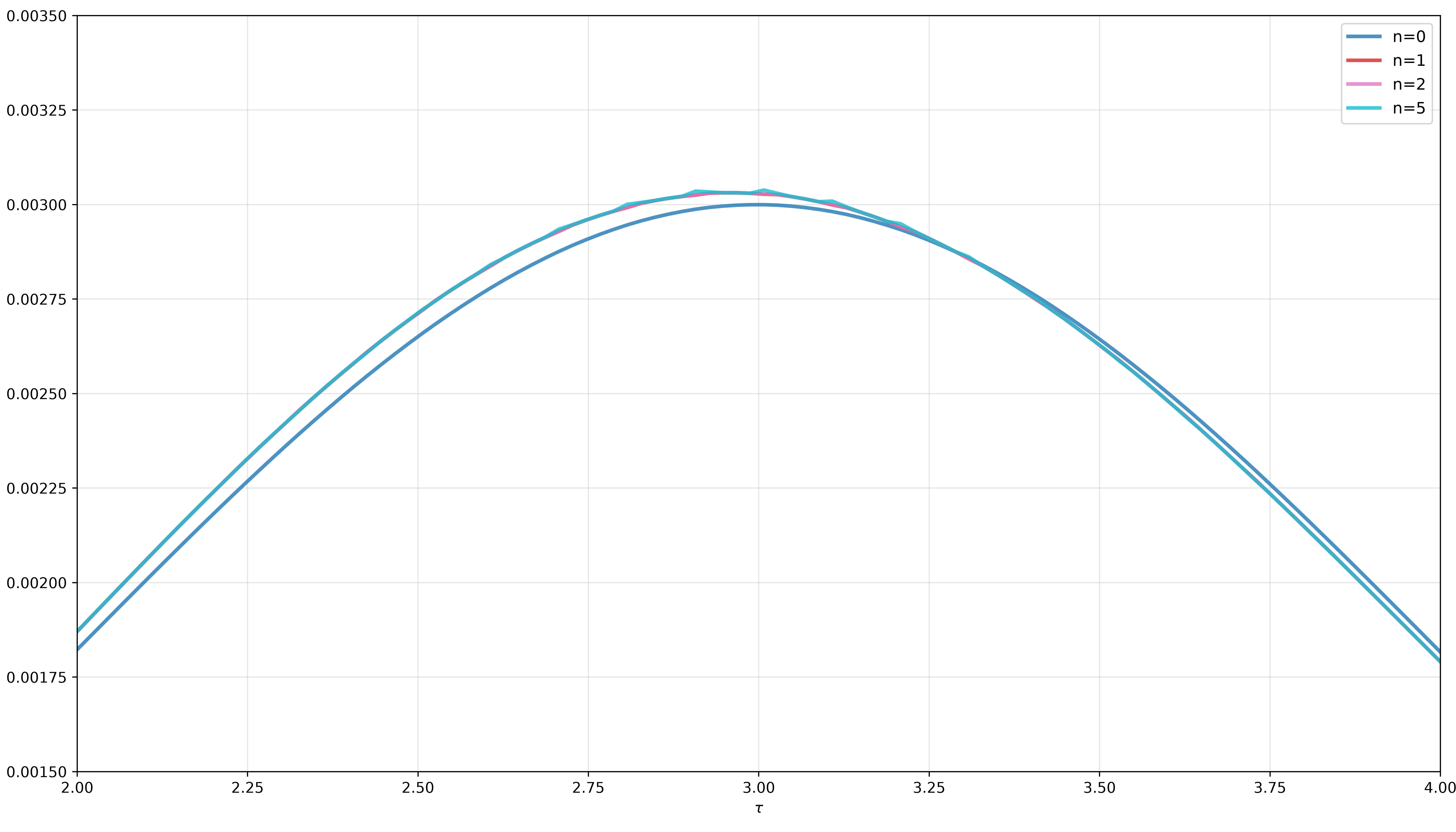}
    \caption{Comparison of different orders of data projection around the peak of a Gaussian pulse \(\eta(L,t) = 0.01 e^{-0.5(t-3)^2}\), \(u(L,t) = 0.003 e^{{-0.5(t-3)^2}}\)  . Around this point the deviation is the most noticeable. For orders higher that one, projections are almost indistinguishable.}\label{fig:proj_comp}
\end{figure}

We also compare the accuracy of the method of data projection in Figure \ref{fig:proj_comp}. We take boundary condition to be an N-wave and then plot zeroth, first, and second order projections. We see that while using first order offers more precision, further increment of order does not offer much gain in accuracy. In fact, for large values of \(n\) some numerical artifacts appear (light blue line with teeth).

\section{Conclusions}
We put forward an explicit solution to a boundary value problem to non-linear shallow water equations for plane inclined beach and inclined U-shaped bay. We demonstrated that from reading at a point of the water elevation and cross-section averaged velocity it is possible to recover the wave field on the entire domain of NSWE. We addressed the issue of complication of boundary conditions using the method of data projections and showed its robustness even for projections of low orders. We can summarise our algorithm as follow.
Take measurements at a point away from shore of water elevation \(\eta(L,t)\) and velocity \(u(L,t)\). First, transform them to dimensional units via \eqref{eq:dim}. Then perform Carrier-Greenspan transform together with data projections. Now we use explicit formula \eqref{eq:psi_simpl_sol_m2} or numerically implement inverse Fourier transform of \eqref{eq:psi_m_inf}  to find hodograph variable \(\psi(\sigma, \tau)\), depending on the shape of the bay. Then we recover \(\phi(\sigma, \tau)\) from the momentum equation and finally perform inverse Carrier-Greenspan transform. 
We then run numerical experiments for various waves which demonstrate good agreement between the initial conditions we choose for manufacturing solution and the initial conditions recovered using our method.

\section{Acknowledgements}
Part of this work was done during the 2026 summer REU program run by AR and was supported by National Science Foundation grant DMS-2307774.
OB, AI, EC, JP, and AR acknowledge support from NSF grant DMS-2307774.
EP's work is an output of a research project implemented as part of the Basic Research Program at the National Research University Higher School of Economics (HSE University), section 1. 

\clearpage\newpage
\bibliographystyle{apalike}
\bibliography{refs.bib}

\appendix

\section{Inverse Fourier transforms of products of Bessel functions}\label{app:bessel_int}
We now show how to analytically evaluate the inverse Fourier transforms of the functions that appear in \eqref{eq:F_G_hats}. They are of the general form
\begin{equation}
\begin{aligned}
    &\hat P(a,b,\omega) = \omega\left(J_1(a\omega) Y_0(b\omega) - Y_1(a\omega) J_0(b\omega)\right), \\
    &\hat Q(a,b,\omega) = J_0(a\omega) Y_0(b\omega) - Y_0(a\omega) J_0(b\omega).
\end{aligned}
\end{equation}
We first evaluate the inverse transform of $\hat Q$. Since $\hat Q$ is an even function with respect to the transform variable $\omega$, we can simply use the inverse cosine transform. 
\begin{equation}
    Q(a,b, \tau)=\frac{1}{\pi}\int_0^\infty \hat Q(a,b, \omega) \cos{(\omega\tau)}\,d\omega. 
\end{equation}
Using the formula found in \cite[sec. 2.13.19, eq. 6]{prudnikov1998integrals}, we end up with
\begin{equation}
    Q(a,b,\tau) = \sign(b-a) \frac{4}{\pi^2\sqrt{(a+b)^2-\tau^2}}\mathbf{K}\left(\frac{(a-b)^2-\tau^2}{(a+b)^2-\tau^2}\right){\1}_{\{|\tau|<|a-b|\}}
\end{equation}
where $\mathbf{K}(m)$ is the complete elliptic integral of the first kind in the parameter convention. 

After that, we can see that
$\hat P(a,b,\omega) = -\partial_a\hat Q(a,b,\omega)$. Since our transform variable is $\omega$, the partial derivative with respect to $a$ can simply be taken out of the transform. 
\begin{equation}
\begin{aligned}
    P(a,b,\tau) &= \mathcal{F}^{-1}\{-\partial_a\hat Q(a,b,\omega)\} \\
    &= -\partial_a\mathcal{F}^{-1}\{\hat Q(a,b,\omega)\} \\
    &=-\partial_a Q(a,b,\tau).
\end{aligned}
\end{equation}
So in the end, it is a simple if extremely tedious matter to take the derivative of $Q$ with respect to $a$ and negate that to finally find $P$.
\end{document}